\documentclass[
 reprint,
 superscriptaddress,
 nofootinbib,
 amsmath,amssymb,
 aps,
 prl,
 longbibliography,
]{revtex4-2}

\usepackage[utf8]{inputenc}
\usepackage{amsmath,amssymb}
\usepackage{graphicx}
\usepackage{bm}
\usepackage{booktabs}
\usepackage{multirow}
\usepackage[dvipsnames]{xcolor}
\definecolor{citegreen}{RGB}{21,155,82}
\definecolor{firebrick}{RGB}{178, 34, 34}
\usepackage{hyperref}
\hypersetup{
    colorlinks=true,
    citecolor=citegreen,
    linkcolor=firebrick,
    urlcolor=teal
}

\begin{document}

\title{Measuring dense nuclear matter parameters with supernova gravitational waves} 

\author{Y.~S.~Abylkairov}
\thanks{These authors contributed equally to this work.}
\affiliation{Energetic Cosmos Laboratory, Nazarbayev University, 010000 Astana, Kazakhstan}
\affiliation{School of Artificial Intelligence and Data Science, Astana IT University, 010000 Astana, Kazakhstan}

\author{A.~Akhmetali}
\thanks{These authors contributed equally to this work.}
\email{Contact author: almat.akhmetali@nu.edu.kz}
\affiliation{Energetic Cosmos Laboratory, Nazarbayev University, 010000 Astana, Kazakhstan}
\affiliation{Department of Physics, Nazarbayev University, 010000 Astana, Kazakhstan}

\author{P.~Cerd\'a-Dur\'an}
\affiliation{Departamento de Astronomía y Astrofísica, Universitat de València, Avinguda Vicent Andrés Estellés 19, 46100 Burjassot (Valencia), Spain}
\affiliation{Observatori Astronòmic, Universitat de València, Catedrático José Beltrán 2, 46980, Paterna, Spain}

\author{J.~A.~Font}
\affiliation{Departamento de Astronomía y Astrofísica, Universitat de València, Avinguda Vicent Andrés Estellés 19, 46100 Burjassot (Valencia), Spain}
\affiliation{Observatori Astronòmic, Universitat de València, Catedrático José Beltrán 2, 46980, Paterna, Spain}

\author{A.~Torres-Forn\'e}
\affiliation{Departamento de Astronomía y Astrofísica, Universitat de València, Avinguda Vicent Andrés Estellés 19, 46100 Burjassot (Valencia), Spain}
\affiliation{Observatori Astronòmic, Universitat de València, Catedrático José Beltrán 2, 46980, Paterna, Spain}

\author{A.~S.~Schneider}
\affiliation{Departamento de Física, Universidade Federal de Santa Catarina, Florian\'opolis, SC 88040-900, Brazil}

\author{E.~O'Connor}
\affiliation{The Oskar Klein Centre, Department of Astronomy, Stockholm University, AlbaNova, SE-106 91 Stockholm, Sweden}

\author{M.~Zanolin}
\affiliation{Department of Physics and Astronomy, Embry-Riddle Aeronautical University, Prescott, AZ 86301, USA}

\author{E.~Abdikamalov}
\affiliation{Energetic Cosmos Laboratory, Nazarbayev University, 010000 Astana, Kazakhstan}
\affiliation{Department of Physics, Nazarbayev University, 010000 Astana, Kazakhstan}

\date{\today}

\begin{abstract}
The equation of state of hot, dense nuclear matter remains poorly constrained. We present the first Bayesian inference of individual nuclear matter parameters from the core-bounce gravitational-wave signals of rapidly rotating core-collapse supernovae, using 2135 simulations with 97 parametrized equations of state and real LIGO--Virgo noise. For a Galactic event, the nucleon effective mass and the symmetry energy are constrained out to $\sim$10 kpc, while the slope and curvature of the symmetry energy require nearby events. These results establish Galactic CCSNe as a probe of dense matter.
\end{abstract}

\maketitle

\textit{Introduction.}---The equation of state (EOS) of dense nuclear matter remains one of the major uncertainties in nuclear astrophysics~\citep{Lattimer16,Oertel17}. It determines the thermodynamic properties of matter at extreme densities and plays a central role in the structure of neutron stars and the dynamics of core-collapse supernovae (CCSNe)~\citep{Lattimer12, Couch13EOS, Wolfe23GW, Rusakov26EOS}. Despite considerable progress in nuclear theory and experiments, the properties of matter at supranuclear densities remain poorly constrained. In particular, different nuclear models lead to substantially different outcomes in supernova simulations~\citep{Schneider19, Yasin20, Andersen21, Powell26ImpactP}.

Observations of neutron stars have provided important constraints on the nuclear EOS. Measurements of neutron-star masses~\citep{Demorest10, Antoniadis13, Cromartie20} and radii~\citep{Riley19,Miller19,Riley21,Miller21}, together with the tidal deformability inferred from gravitational waves (GWs) emitted during binary neutron-star mergers~\citep{Abbott17GW170817,Abbott18EOS,De18}, have reduced the range of viable EOS models. However, these observations primarily probe the properties of cold neutron-star matter. In contrast, CCSNe involve matter at high temperatures and rapidly changing densities and compositions, providing a complementary opportunity to investigate the nuclear EOS under conditions that are difficult to reproduce in terrestrial experiments~\citep{Oertel17}.

CCSNe emit GWs that carry information about their sources, offering the potential to infer their physical properties from GW observations~\citep{mueller26review}. At core bounce, a shock wave forms at the edge of the inner core and propagates outward. The subsequent post-bounce evolution involves complex hydrodynamic processes, including convection, turbulence, and non-radial oscillations of the newly formed proto-neutron star (PNS)~\citep{Janka12, Burrows21}. Deviations from spherical symmetry associated with these processes generate GWs, with a substantial contribution from PNS oscillations \citep{mezzacappa25colloquium}. In slowly rotating models, these oscillations are excited by post-bounce hydrodynamic instabilities and turbulence, producing a stochastic GW signal~\citep{radice:19gw}. Rapidly rotating cores, in contrast, exhibit a qualitatively different signature: the centrifugally deformed core produces a strong GW burst at bounce, followed by damped ring-down oscillations of the PNS~\citep{Dimmelmeier08,Fuller15}. This signal is largely deterministic, and its amplitude and frequency depend on both the rotational properties of the collapsing core~\citep{Abdikamalov14,Pajkos21} and the nuclear EOS~\citep{Dimmelmeier08,Richers17}.


The sensitivity of the bounce signal to the nuclear EOS has motivated efforts to extract nuclear-physics information from it. Machine-learning methods have been applied to classify EOS models using simulated GW signals~\citep{Edwards21, chao22determining, Mitra24, Abylkairov24Evaluating,Abylkairov2025assessing, Akhmetali26Toward, Akhmetali26EOS, Sakan26Entropy}, demonstrating that the signal contains sufficient information to distinguish between different EOSs. Template-based Bayesian inference has also been explored. Pastor-Marcos et al.~\citep{PastorMarcos24} developed a simple waveform template to describe the early post-bounce signals of rapidly rotating models and used it to infer PNS properties from simulated observations with a LIGO--Virgo network. However, distinguishing between a discrete set of EOS models is fundamentally different from measuring the underlying properties of nuclear matter. The latter can be described through a parametrized family of EOSs, in which nuclear matter is characterized by parameters governing its symmetric and asymmetric components~\citep{Lattimer16,Margueron18}. These parameters leave distinct imprints on the GW signal. Determining which can be constrained by GW observations, and with what precision, therefore requires a dedicated parameter-estimation study.

In this Letter, we investigate whether individual nuclear matter parameters can be directly constrained from the GW signals of Galactic CCSNe using Bayesian inference. We focus on Galactic events because currently operating GW detectors are sensitive to most CCSN signals only out to distances of a few kpc~\citep{Szczepanczyk21}. Among the possible signals, we consider the core-bounce and early post-bounce ring-down signals of rapidly rotating models. Although rapidly rotating progenitors are expected to be relatively rare compared with slowly rotating ones~\citep{Heger05}, their early GW emission can be modeled accurately at modest computational cost using axisymmetric simulations with simplified neutrino physics~\citep{ott:07cqg}. This makes it possible to construct large waveform catalogs and to perform systematic parameter inference. We employ a catalog of 2135 axisymmetric simulations spanning 97 nuclear EOSs, parametrized by 8 nuclear matter parameters~\citep{Schneider17,Schneider19}, and a range of rotational configurations. We assess the measurability of five of these parameters as a function of the network signal-to-noise ratio (SNR) and source distance: the nucleon effective mass $m^\star$, evaluated for neutrons in symmetric nuclear matter at the nuclear saturation density $n_{\rm sat}$, the symmetry energy $\varepsilon_{\rm sym}$ and its slope $L_{\rm sym}$, the incompressibility $K_{\rm sat}$, and the symmetry-energy curvature $K_{\rm sym}$. The remaining three parameters, the neutron-proton effective-mass splitting $\Delta m^\star$ and the pressures of symmetric and pure neutron matter at $4n_{\rm sat}$, $P_{\rm SNM}$ and $P_{\rm PNM}$, have a substantially weaker imprint on the signal and are treated as nuisance parameters. The weak imprint of the pressures is expected, since the densities reached in the PNS shortly after bounce remain well below $4n_{\rm sat}$.

\textit{Simulations and waveform model.}---We obtain the GW signals from axisymmetric general-relativistic simulations performed with the \texttt{CoCoNuT} code~\citep{Dimmelmeier02a,dimmelmeier:05MdM} for the $12\,M_\odot$ progenitor of Woosley \& Heger~\citep{woosley:07}. Each of the 97 EOSs is combined with 22 rotational configurations, obtained by varying the central angular velocity $\Omega_0$ and the degree of differential rotation $A$, and characterized by the ratio of rotational kinetic energy to gravitational binding energy at bounce, $0.02\leq T/|W|\leq0.06$. The lower bound excludes weak, noise-dominated signals, while the upper bound avoids configurations where centrifugal support alters collapse and bounce dynamics, potentially changing the waveform's EOS sensitivity. Since Bayesian inference requires waveforms throughout the parameter space, we construct a waveform surrogate that interpolates the signal from $-2$ to $6$ ms relative to bounce as a function of the eight EOS parameters, $T/|W|$, and $\log_{10}A$. We train the surrogate on 89 EOSs and validate it on the 176 waveforms of eight held-out EOSs, for which the median mismatch is $1.2\times10^{-4}$.

\textit{Galactic population and inference.}---The held-out waveforms define a synthetic population of 176 CCSNe that trace the Galactic thin disk~\citep{adams13observing}. We inject these numerical waveforms into real O4b noise of the LIGO Hanford, LIGO Livingston, and Virgo detectors~\citep{GWOSC_O4b}, so that the analysis includes the effect of surrogate errors. We analyze the 132 events with network SNR $\rho\geq8$ using nested sampling~\citep{Skilling06,Speagle20} in \texttt{Bilby}~\citep{Ashton2019}. The 16 sampled parameters include the eight EOS parameters, the two rotational parameters, and six extrinsic parameters, with priors on the distance, sky position, and bounce time informed by neutrino observations~\citep{Kashiwagi24,Pagliaroli09,Kachelriess05}. See \hyperref[sec:supplemental]{Supplemental Material} for details.

\begin{figure*}[t!]
    \centering
    \includegraphics[width=\textwidth]{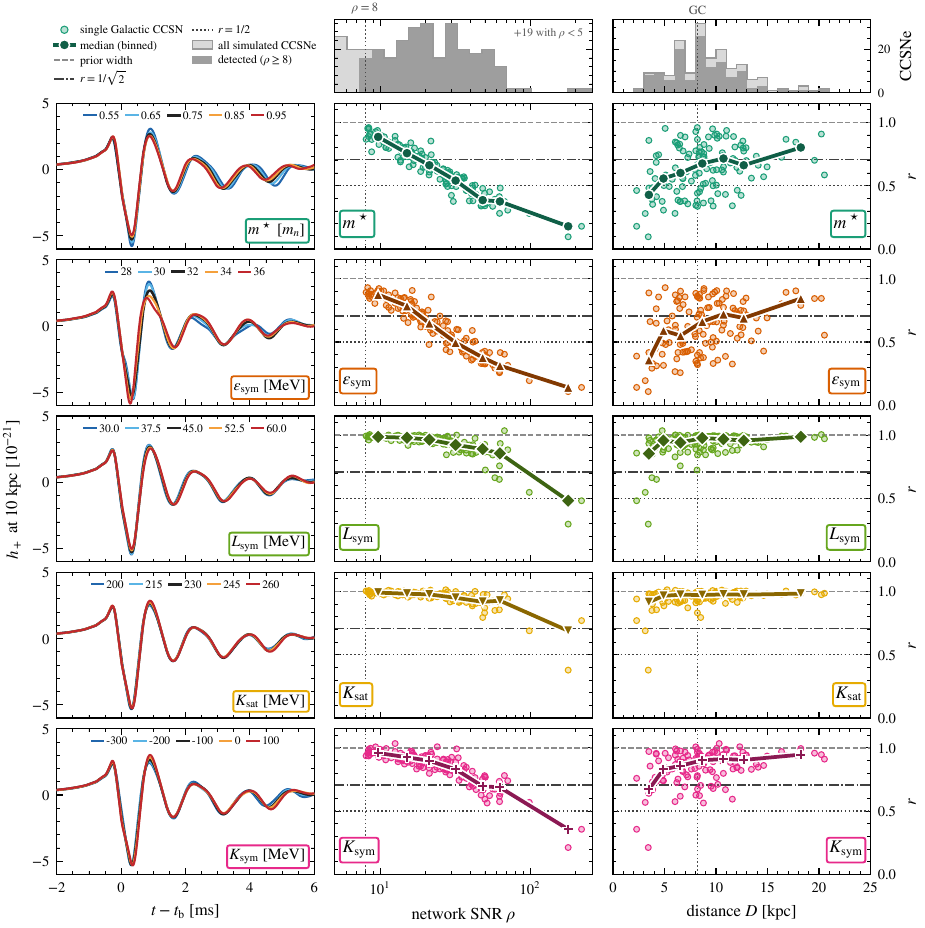}
    \caption{
    GW waveform variations and constraints on individual nuclear matter parameters from Galactic CCSNe. Left: representative bounce signals obtained by varying each parameter while keeping the remaining ones fixed. Middle and right: ratio $r$ between the posterior and prior 90\% credible-interval widths as a function of the network SNR $\rho$ and source distance, with points for individual events and solid curves for binned medians. Horizontal lines mark $r=1$, $1/\sqrt{2}$, and $0.5$, and vertical lines mark $\rho=8$ and the distance to the Galactic center. The upper histograms show the SNR and distance distributions of the simulated sources.
    }
    \label{fig:constraints}
\end{figure*}

\textit{Results.}---We first examine how variations in individual nuclear matter parameters affect the GW bounce and early post-bounce signal. The left column of Fig.~\ref{fig:constraints} shows representative waveforms obtained by varying each parameter while keeping the remaining ones fixed. In particular, variations in the nucleon effective mass $m^\star$ and symmetry energy $\varepsilon_{\rm sym}$ produce relatively pronounced changes in the GW signal. By comparison, variations in $L_{\rm sym}$, $K_{\rm sat}$, and $K_{\rm sym}$ generally produce smaller differences. The sensitivity of the GW signal to the individual nuclear matter parameters is therefore not uniform, which motivates a quantitative assessment of their measurability.

To quantify the information that can be extracted from an observation, we introduce the ratio $r$ between the widths of the 90\% credible intervals of the posterior and prior distributions,
\begin{equation}
    r =
    \frac{\Delta\theta_{\mathrm{post}}^{90\%}}
         {\Delta\theta_{\mathrm{prior}}^{90\%}},
    \label{eq:r}
\end{equation}
where $\theta$ denotes the parameter of interest. A value of $r=1$ indicates that the posterior width is equal to the prior width, whereas $r<1$ corresponds to a reduction in the uncertainty. We adopt $r=1/\sqrt{2}$ and $r=0.5$ as reference thresholds, corresponding to reductions in the 90\% credible-interval width by factors of $\sqrt{2}$ and two, respectively. For Gaussian prior and likelihood, these correspond to cases in which the information contributed by the data equals that of the prior and exceeds it by a factor of three, respectively. 

The middle column of Fig.~\ref{fig:constraints} shows the dependence of $r$ on the network SNR for the five nuclear matter parameters. The results are obtained for the 132 detected events of the simulated Galactic population. The constraints generally improve with increasing SNR, although the degree of improvement differs substantially between parameters. The strongest constraints are obtained for $m^\star$ and $\varepsilon_{\rm sym}$, both with a median value of $r=0.64$ across the simulated population. In contrast, the corresponding median values for $L_{\rm sym}$, $K_{\rm sat}$, and $K_{\rm sym}$ are $0.96$, $0.97$, and $0.89$, respectively, indicating substantially weaker constraints.

The two reference thresholds further illustrate these differences. For $m^\star$ and $\varepsilon_{\rm sym}$, the binned median reaches $r<1/\sqrt{2}$ at network SNRs of $\sim$18 and $\sim$19, respectively. Reducing the posterior uncertainty by a factor of two requires an SNR of $\sim$35 and $\sim$30 for $m^\star$ and $\varepsilon_{\rm sym}$, respectively. The constraints on $L_{\rm sym}$ and $K_{\rm sym}$ require substantially higher SNRs, reaching $r<1/\sqrt{2}$ at $\sim$95 and $\sim$50, respectively. The stronger threshold $r<0.5$ is reached for $K_{\rm sym}$ at an SNR of $\sim$100. Although $L_{\rm sym}$ also reaches this threshold at an SNR of $\sim$180, this occurs for only two events in the simulated population. For $K_{\rm sat}$, the weaker threshold $r<1/\sqrt{2}$ is reached at an SNR of $\sim$180, also for only two events, while the stronger threshold is not achieved.

We next examine how these constraints depend on source distance. The right column of Fig.~\ref{fig:constraints} shows the same population as a function of source distance. As expected, nearby events generally provide more informative measurements because their GW signals are stronger. For both $m^\star$ and $\varepsilon_{\rm sym}$, the binned median reaches $r<1/\sqrt{2}$ at distances of up to $\sim$10 kpc. The more stringent threshold $r<0.5$ is achieved for events within $\sim$5 kpc for both parameters.

The distance reach is considerably smaller for the remaining nuclear matter parameters. For $K_{\rm sym}$, the binned median reaches $r<1/\sqrt{2}$ only for events within $\sim$4 kpc, while $r<0.5$ is achieved only by individual events within $\sim$3 kpc. For $L_{\rm sym}$, the binned median remains above $1/\sqrt{2}$ at all distances, and the threshold is reached only by individual events within $\sim$4 kpc. Similarly, for $K_{\rm sat}$, neither threshold is reached by the binned median, although both are attained by individual events at distances below $\sim$4 kpc.

The scatter in the distance-dependent constraints shows that source distance alone does not determine the precision of parameter estimation. CCSNe at similar distances can produce different posterior uncertainties because of variations in their intrinsic GW signals and in their projection onto the detector network. The measurability of individual nuclear matter parameters therefore depends not only on the distance but also on the inclination, sky position, and rotational properties of the source.

\begin{figure}[t!]
    \centering
    \includegraphics[width=\linewidth]{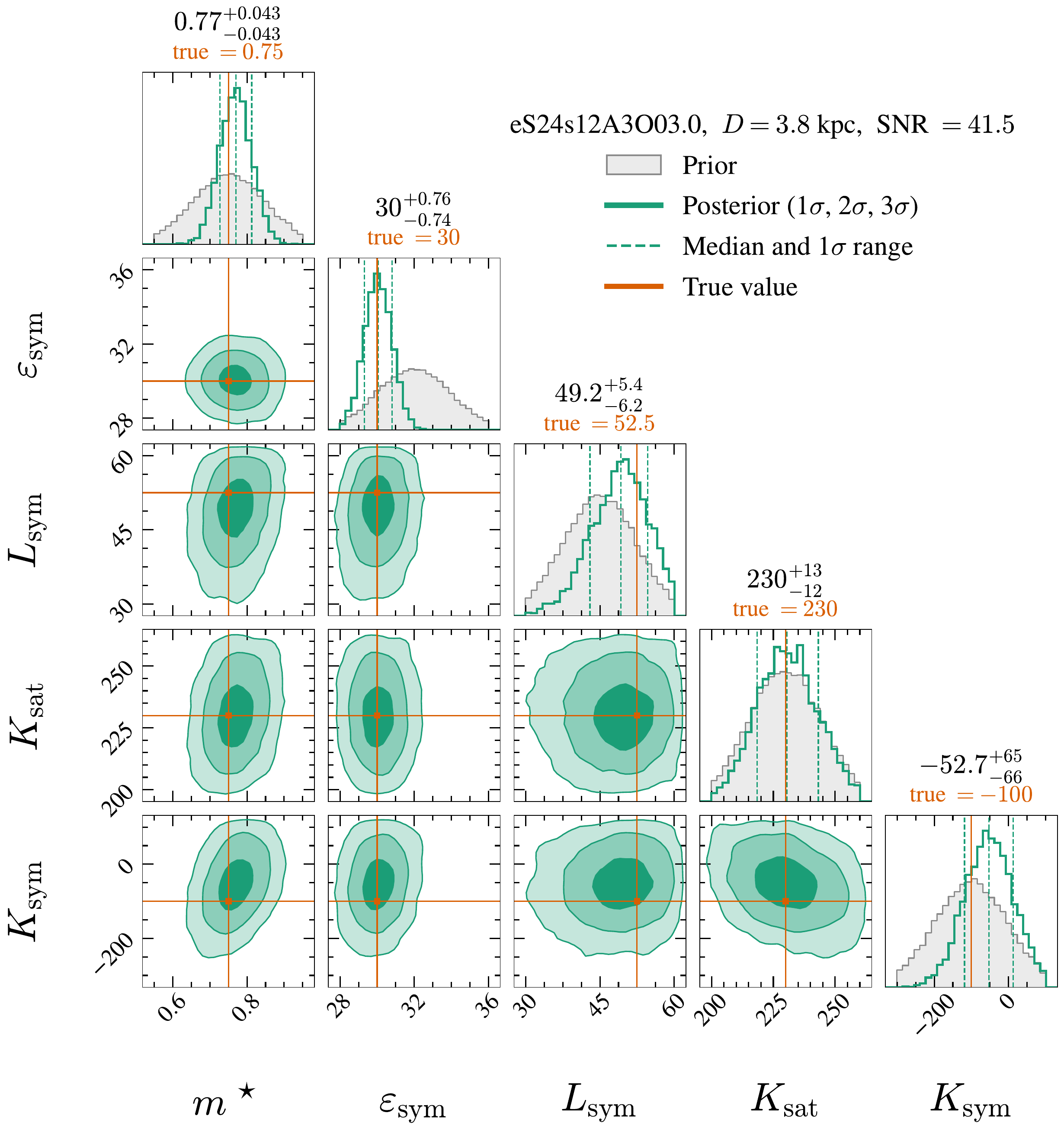}
    \caption{
    Posterior distributions of the five nuclear matter parameters for a representative Galactic CCSN at a distance of $D=3.8$ kpc and network SNR $\rho=41.5$. The diagonal panels show the marginalized one-dimensional posteriors, while the off-diagonal panels show the joint distributions. Green contours indicate the $1\sigma$, $2\sigma$, and $3\sigma$ credible regions. Gray distributions represent the priors, and orange lines mark the injected parameter values. The values above the diagonal panels indicate the posterior medians and their $1\sigma$ credible intervals.
    }
    \label{fig:corner}
\end{figure}

The population results characterize the constraints statistically. To illustrate how they translate into the simultaneous recovery of nuclear matter parameters from an individual observation, we consider a representative Galactic CCSN at a distance of $D=3.8$ kpc, with a network SNR of $\rho=41.5$. Figure~\ref{fig:corner} shows the resulting marginalized and joint posterior distributions for the five parameters.

The strongest constraints are obtained for $m^\star$ and $\varepsilon_{\rm sym}$. We recover $m^\star=0.77\pm0.043$, compared to the injected value of $0.75$, and $\varepsilon_{\rm sym}=30.0^{+0.76}_{-0.74}$ MeV, consistent with the injected value of $30$ MeV. These correspond to relative uncertainties of 6\% and 2.5\%, respectively. For the remaining parameters, we obtain $L_{\rm sym}=49.2^{+5.4}_{-6.2}$ MeV, compared to the injected value of $52.5$ MeV, $K_{\rm sat}=230^{+13}_{-12}$ MeV, compared to $230$ MeV, and $K_{\rm sym}=-53\pm65$ MeV, compared to $-100$ MeV. All five injected values lie within their respective $1\sigma$ uncertainties. Notably, the $\varepsilon_{\rm sym}$ and $L_{\rm sym}$ posteriors shift away from their prior centers of 32 and 45 MeV, respectively, toward the injected values, indicating that the measurements are informed by the data. A single sufficiently strong GW observation can therefore provide simultaneous information about several properties of dense nuclear matter.

Overall, the GW bounce signal contains measurable information about individual nuclear matter parameters, although the amount of this information differs substantially between them. A Galactic CCSN can constrain $m^\star$ and $\varepsilon_{\rm sym}$ over a considerable fraction of the Galactic disk, whereas $L_{\rm sym}$ and $K_{\rm sym}$ require nearby events and $K_{\rm sat}$ remains largely unconstrained.

\textit{Conclusions.}---In this Letter, we have presented the first Bayesian inference of individual nuclear matter parameters from the GW bounce signal of Galactic CCSNe. Our results show that the information carried by the signal differs substantially between parameters: $m^\star$ and $\varepsilon_{\rm sym}$ are measurable over a considerable fraction of the Galactic disk, whereas $L_{\rm sym}$ and $K_{\rm sym}$ require nearby events and $K_{\rm sat}$ remains largely unconstrained.

The different sensitivities reflect how individual nuclear matter parameters influence the dynamics of core bounce and the subsequent PNS oscillations. The effective mass $m^\star$ governs the thermal properties of hot nuclear matter and has a strong impact on the core-collapse dynamics~\citep{Schneider19}, while $\varepsilon_{\rm sym}$ sets the energy cost of the neutron excess in the collapsing core. Variations in these two parameters produce relatively pronounced changes in the bounce amplitude and waveform morphology, making their effects more readily distinguishable. The imprints of $L_{\rm sym}$, $K_{\rm sat}$, and $K_{\rm sym}$ are weaker, resulting in broader posterior distributions. Correlations between the five parameters are mild in our analysis, although they may become more important in EOS parametrizations in which more parameters are varied simultaneously.

Unlike previous studies that classified individual EOS models~\citep{Edwards21,Mitra24,Akhmetali26Toward}, we directly measure the underlying nuclear matter parameters. Our results demonstrate that Bayesian parameter estimation can provide quantitative constraints on selected nuclear matter properties, while revealing substantial differences in their measurability.

These constraints are obtained in a controlled setting, in which the injected signals and the waveform model belong to the same family of simulations. They should therefore be viewed as an optimistic estimate, effectively an upper bound on the precision achievable with the bounce signal, rather than a forecast for a real event, whose progenitor and EOS will not coincide with any model in our catalog. Several limitations follow from this setup. First, the EOS catalog consists of four parameter families in which only two nuclear matter parameters are varied at a time, while the remaining parameters are fixed at reference values. Consequently, the inferred constraints are conditional on the adopted EOS parametrization and may become weaker when all parameters are allowed to vary simultaneously. Second, all EOSs are constructed within a single framework~\citep{Schneider17,Schneider19}. Other frameworks, such as relativistic mean-field models, may differ in higher-order terms and in the definition of the effective mass even for the same empirical parameters, which introduces an additional source of systematic uncertainty. Third, our simulations employ a single progenitor model, and variations in progenitor structure may affect the relationship between the GW waveform and the nuclear EOS. Our previous machine-learning study suggests that EOS information remains accessible when several progenitors are included~\citep{Akhmetali26Toward}. Fourth, we focus on rapidly rotating cores, which produce comparatively strong and coherent bounce signals. Since stellar evolution models predict that most massive stars reach core collapse with slowly rotating cores~\citep{Heger05}, the measurement prospects presented here apply only to the rapidly rotating fraction of Galactic CCSNe.

Overall, our results suggest that the GW bounce and ring-down signal is a potential probe of properties of dense nuclear matter. In particular, individual Galactic CCSNe could provide constraints on $m^\star$ and $\varepsilon_{\rm sym}$, complementing the information obtained from neutron-star observations and terrestrial nuclear experiments. A direct test of the model dependence is to analyze signals from progenitors and EOS frameworks outside the training set, for which the true parameters are known, and to quantify the resulting biases. The inference for a real event will ultimately require marginalizing over such model systematics, together with waveform-modeling uncertainties, which become increasingly important at the higher SNRs expected for third-generation detectors~\citep{Moore14,Doctor17}. Extending this approach to a broader range of progenitors, more general EOS parametrizations, and waveform models that account for their own uncertainties will be essential for realizing the full potential of CCSN GW observations.


\textit{Data availability.}---The LIGO and Virgo strain data used in this work are publicly available from the Gravitational Wave Open Science Center~\citep{GWOSC_O4b} (dataset \texttt{GWOSC\_O4b\_16KHZ\_R1}). The simulated GW waveforms will be made publicly available through Zenodo and the project website at \url{https://ccsn-gw.github.io/}. The EOS tables were generated with the open-source \texttt{SROEOS} code~\citep{Schneider17}, available at \url{https://bitbucket.org/andschn/sroeos/}. The analysis uses the publicly available Python packages \texttt{Bilby}~\citep{Ashton2019}, \texttt{dynesty}~\citep{Speagle20}, \texttt{NumPy}~\citep{Harris20}, \texttt{SciPy}~\citep{Virtanen20}, \texttt{pandas}~\citep{McKinney10}, \texttt{Matplotlib}~\citep{Hunter07}, and \texttt{seaborn}~\citep{Waskom21}. The waveform surrogate and the analysis scripts are available from the corresponding author upon reasonable request.


\bibliography{ref}

@ARTICLE{Lattimer12,
       author = {{Lattimer}, James M.},
        title = "{The Nuclear Equation of State and Neutron Star Masses}",
      journal = {Annual Review of Nuclear and Particle Science},
         year = 2012,
       volume = {62},
        pages = {485-515},
          doi = {10.1146/annurev-nucl-102711-095018},
archivePrefix = {arXiv},
       eprint = {1305.3510},
 primaryClass = {nucl-th}
}

@ARTICLE{Lattimer16,
       author = {{Lattimer}, J.~M. and {Prakash}, M.},
        title = "{The equation of state of hot, dense matter and neutron stars}",
      journal = {Physics Reports},
         year = 2016,
       volume = {621},
        pages = {127-164},
          doi = {10.1016/j.physrep.2015.12.005},
archivePrefix = {arXiv},
       eprint = {1512.07820},
 primaryClass = {astro-ph.SR}
}

@ARTICLE{Oertel17,
       author = {{Oertel}, M. and {Hempel}, M. and {Kl{\"a}hn}, T. and {Typel}, S.},
        title = "{Equations of state for supernovae and compact stars}",
      journal = {Reviews of Modern Physics},
         year = 2017,
       volume = {89},
       number = {1},
          eid = {015007},
        pages = {015007},
          doi = {10.1103/RevModPhys.89.015007},
archivePrefix = {arXiv},
       eprint = {1610.03361},
 primaryClass = {astro-ph.HE}
}

@ARTICLE{Couch13EOS,
       author = {{Couch}, Sean M.},
        title = "{The Dependence of the Neutrino Mechanism of Core-collapse Supernovae on the Equation of State}",
      journal = {\apj},
         year = 2013,
        month = mar,
       volume = {765},
       number = {1},
          eid = {29},
        pages = {29},
          doi = {10.1088/0004-637X/765/1/29},
archivePrefix = {arXiv},
       eprint = {1206.4724},
 primaryClass = {astro-ph.HE},
       adsurl = {https://scixplorer.org/abs/2013ApJ...765...29C}
}

@ARTICLE{Wolfe23GW,
       author = {{Wolfe}, Noah E. and {Fr{\"o}hlich}, Carla and {Miller}, Jonah M. and {Torres-Forn{\'e}}, Alejandro and {Cerd{\'a}-Dur{\'a}n}, Pablo},
        title = "{Gravitational Wave Eigenfrequencies from Neutrino-driven Core-collapse Supernovae}",
      journal = {\apj},
         year = 2023,
        month = sep,
       volume = {954},
       number = {2},
          eid = {161},
        pages = {161},
          doi = {10.3847/1538-4357/ace693},
archivePrefix = {arXiv},
       eprint = {2303.16962},
 primaryClass = {astro-ph.HE},
       adsurl = {https://ui.adsabs.harvard.edu/abs/2023ApJ...954..161W}
}

@ARTICLE{mezzacappa25colloquium,
       author = {{Mezzacappa}, A. and {Zanolin}, M.},
        title = "{Colloquium: Gravitational waves from neutrino-driven core collapse supernovae}",
      journal = {Reviews of Modern Physics},
         year = 2025,
        month = oct,
       volume = {97},
       number = {4},
          eid = {041002},
        pages = {041002},
          doi = {10.1103/pv6p-dtr2},
       adsurl = {https://ui.adsabs.harvard.edu/abs/2025RvMP...97d1002M}
}

@ARTICLE{Rusakov26EOS,
       author = {{Rusakov}, Aleksandr and {Burrows}, Adam and {Wang}, Tianshu and {Vartanyan}, David},
        title = "{An Exploration of the Equation of State Dependence of Core-collapse Supernova Explosion Outcomes and Signatures}",
      journal = {\apj},
         year = 2026,
        month = may,
       volume = {1003},
       number = {1},
          eid = {40},
        pages = {40},
          doi = {10.3847/1538-4357/ae61ac},
archivePrefix = {arXiv},
       eprint = {2602.09025},
 primaryClass = {astro-ph.HE},
       adsurl = {https://scixplorer.org/abs/2026ApJ..1003...40R}
}

@ARTICLE{Burrows21,
       author = {{Burrows}, Adam and {Vartanyan}, David},
        title = "{Core-collapse supernova explosion theory}",
      journal = {Nature},
         year = 2021,
       volume = {589},
       number = {7840},
        pages = {29-39},
          doi = {10.1038/s41586-020-03059-w},
archivePrefix = {arXiv},
       eprint = {2009.14157},
 primaryClass = {astro-ph.SR}
}

@ARTICLE{Janka12,
       author = {{Janka}, Hans-Thomas},
        title = "{Explosion Mechanisms of Core-Collapse Supernovae}",
      journal = {Annual Review of Nuclear and Particle Science},
         year = 2012,
       volume = {62},
        pages = {407-451},
          doi = {10.1146/annurev-nucl-102711-094901},
archivePrefix = {arXiv},
       eprint = {1206.2503},
 primaryClass = {astro-ph.SR}
}

@ARTICLE{Demorest10,
       author = {{Demorest}, P.~B. and {Pennucci}, T. and {Ransom}, S.~M. and {Roberts}, M.~S.~E. and {Hessels}, J.~W.~T.},
        title = "{A two-solar-mass neutron star measured using Shapiro delay}",
      journal = {Nature},
         year = 2010,
       volume = {467},
       number = {7319},
        pages = {1081-1083},
          doi = {10.1038/nature09466},
archivePrefix = {arXiv},
       eprint = {1010.5788},
 primaryClass = {astro-ph.HE}
}

@ARTICLE{Antoniadis13,
       author = {{Antoniadis}, John and others},
        title = "{A Massive Pulsar in a Compact Relativistic Binary}",
      journal = {Science},
         year = 2013,
       volume = {340},
       number = {6131},
          eid = {1233232},
        pages = {1233232},
          doi = {10.1126/science.1233232},
archivePrefix = {arXiv},
       eprint = {1304.6875},
 primaryClass = {astro-ph.HE}
}

@ARTICLE{Cromartie20,
       author = {{Cromartie}, H.~T. and others},
        title = "{Relativistic Shapiro delay measurements of an extremely massive millisecond pulsar}",
      journal = {Nature Astronomy},
         year = 2020,
       volume = {4},
        pages = {72-76},
          doi = {10.1038/s41550-019-0880-2},
archivePrefix = {arXiv},
       eprint = {1904.06759},
 primaryClass = {astro-ph.HE}
}

@ARTICLE{Riley19,
       author = {{Riley}, Thomas E. and others},
        title = "{A NICER View of PSR J0030+0451: Millisecond Pulsar Parameter Estimation}",
      journal = {The Astrophysical Journal Letters},
         year = 2019,
       volume = {887},
       number = {1},
          eid = {L21},
        pages = {L21},
          doi = {10.3847/2041-8213/ab481c},
archivePrefix = {arXiv},
       eprint = {1912.05702},
 primaryClass = {astro-ph.HE}
}

@ARTICLE{Miller19,
       author = {{Miller}, M.~C. and others},
        title = "{PSR J0030+0451 Mass and Radius from NICER Data and Implications for the Properties of Neutron Star Matter}",
      journal = {The Astrophysical Journal Letters},
         year = 2019,
       volume = {887},
       number = {1},
          eid = {L24},
        pages = {L24},
          doi = {10.3847/2041-8213/ab50c5},
archivePrefix = {arXiv},
       eprint = {1912.05705},
 primaryClass = {astro-ph.HE}
}

@ARTICLE{Riley21,
       author = {{Riley}, Thomas E. and others},
        title = "{A NICER View of the Massive Pulsar PSR J0740+6620 Informed by Radio Timing and XMM-Newton Spectroscopy}",
      journal = {The Astrophysical Journal Letters},
         year = 2021,
       volume = {918},
       number = {2},
          eid = {L27},
        pages = {L27},
          doi = {10.3847/2041-8213/ac0a81},
archivePrefix = {arXiv},
       eprint = {2105.06980},
 primaryClass = {astro-ph.HE}
}

@ARTICLE{Miller21,
       author = {{Miller}, M.~C. and others},
        title = "{The Radius of PSR J0740+6620 from NICER and XMM-Newton Data}",
      journal = {The Astrophysical Journal Letters},
         year = 2021,
       volume = {918},
       number = {2},
          eid = {L28},
        pages = {L28},
          doi = {10.3847/2041-8213/ac089b},
archivePrefix = {arXiv},
       eprint = {2105.06979},
 primaryClass = {astro-ph.HE}
}

@ARTICLE{Abbott17GW170817,
       author = {{Abbott}, B.~P. and others},
        title = "{GW170817: Observation of Gravitational Waves from a Binary Neutron Star Inspiral}",
      journal = {Physical Review Letters},
         year = 2017,
       volume = {119},
       number = {16},
          eid = {161101},
        pages = {161101},
          doi = {10.1103/PhysRevLett.119.161101},
archivePrefix = {arXiv},
       eprint = {1710.05832},
 primaryClass = {gr-qc}
}

@ARTICLE{Abbott18EOS,
       author = {{Abbott}, B.~P. and others},
        title = "{GW170817: Measurements of Neutron Star Radii and Equation of State}",
      journal = {Physical Review Letters},
         year = 2018,
       volume = {121},
       number = {16},
          eid = {161101},
        pages = {161101},
          doi = {10.1103/PhysRevLett.121.161101},
archivePrefix = {arXiv},
       eprint = {1805.11581},
 primaryClass = {gr-qc}
}

@ARTICLE{De18,
       author = {{De}, Soumi and {Finstad}, Daniel and {Lattimer}, James M. and {Brown}, Duncan A. and {Berger}, Edo and {Biwer}, Christopher M.},
        title = "{Tidal Deformabilities and Radii of Neutron Stars from the Observation of GW170817}",
      journal = {Physical Review Letters},
         year = 2018,
       volume = {121},
       number = {9},
          eid = {091102},
        pages = {091102},
          doi = {10.1103/PhysRevLett.121.091102},
archivePrefix = {arXiv},
       eprint = {1804.08583},
 primaryClass = {astro-ph.HE},
         note = {Erratum: Phys. Rev. Lett. 121, 259902 (2018)}
}

@ARTICLE{Dimmelmeier08,
       author = {{Dimmelmeier}, Harald and {Ott}, Christian D. and {Marek}, Andreas and {Janka}, H.-Thomas},
        title = "{Gravitational wave burst signal from core collapse of rotating stars}",
      journal = {Physical Review D},
         year = 2008,
       volume = {78},
       number = {6},
          eid = {064056},
        pages = {064056},
          doi = {10.1103/PhysRevD.78.064056},
archivePrefix = {arXiv},
       eprint = {0806.4953},
 primaryClass = {astro-ph}
}

@ARTICLE{Fuller15,
       author = {{Fuller}, J. and {Klion}, H. and {Abdikamalov}, E. and {Ott}, C.~D.},
        title = "{Supernova seismology: gravitational wave signatures of rapidly rotating core collapse}",
      journal = {Monthly Notices of the Royal Astronomical Society},
         year = 2015,
       volume = {450},
       number = {1},
        pages = {414-427},
          doi = {10.1093/mnras/stv698},
archivePrefix = {arXiv},
       eprint = {1501.06951},
 primaryClass = {astro-ph.HE}
}

@ARTICLE{Abdikamalov14,
       author = {{Abdikamalov}, Ernazar and {Gossan}, Sarah and {DeMaio}, Alexandra M. and {Ott}, Christian D.},
        title = "{Measuring the angular momentum distribution in core-collapse supernova progenitors with gravitational waves}",
      journal = {Physical Review D},
         year = 2014,
       volume = {90},
       number = {4},
          eid = {044001},
        pages = {044001},
          doi = {10.1103/PhysRevD.90.044001},
archivePrefix = {arXiv},
       eprint = {1311.3678},
 primaryClass = {astro-ph.SR}
}

@ARTICLE{Richers17,
       author = {{Richers}, Sherwood and {Ott}, Christian D. and {Abdikamalov}, Ernazar and {O'Connor}, Evan and {Sullivan}, Chris},
        title = "{Equation of state effects on gravitational waves from rotating core collapse}",
      journal = {Physical Review D},
         year = 2017,
       volume = {95},
       number = {6},
          eid = {063019},
        pages = {063019},
          doi = {10.1103/PhysRevD.95.063019},
archivePrefix = {arXiv},
       eprint = {1701.02752},
 primaryClass = {astro-ph.HE}
}

@ARTICLE{Pajkos21,
       author = {{Pajkos}, Michael A. and {Warren}, MacKenzie L. and {Couch}, Sean M. and {O'Connor}, Evan P. and {Pan}, Kuo-Chuan},
        title = "{Determining the Structure of Rotating Massive Stellar Cores with Gravitational Waves}",
      journal = {The Astrophysical Journal},
         year = 2021,
       volume = {914},
       number = {2},
          eid = {80},
        pages = {80},
          doi = {10.3847/1538-4357/abfb65},
archivePrefix = {arXiv},
       eprint = {2011.09000},
 primaryClass = {astro-ph.HE}
}

@ARTICLE{chao22determining,
       author = {{Chao}, Yang-Sheng and {Su}, Chen-Zhi and {Chen}, Ting-Yuan and {Wang}, Daw-Wei and {Pan}, Kuo-Chuan},
        title = "{Determining the Core Structure and Nuclear Equation of State of Rotating Core-collapse Supernovae with Gravitational Waves by Convolutional Neural Networks}",
      journal = {\apj},
         year = 2022,
        month = nov,
       volume = {939},
       number = {1},
          eid = {13},
        pages = {13},
          doi = {10.3847/1538-4357/ac930e},
archivePrefix = {arXiv},
       eprint = {2209.10089},
 primaryClass = {astro-ph.HE},
       adsurl = {https://ui.adsabs.harvard.edu/abs/2022ApJ...939...13C}
}

@ARTICLE{Edwards21,
       author = {{Edwards}, Matthew C.},
        title = "{Classifying the equation of state from rotating core collapse gravitational waves with deep learning}",
      journal = {Physical Review D},
         year = 2021,
       volume = {103},
       number = {2},
          eid = {024025},
        pages = {024025},
          doi = {10.1103/PhysRevD.103.024025},
archivePrefix = {arXiv},
       eprint = {2009.07367},
 primaryClass = {astro-ph.IM}
}

@ARTICLE{Mitra24,
       author = {{Mitra}, Ayan and {Orel}, Daniil and {Abylkairov}, Y.~Sultan and {Shukirgaliyev}, Bekdaulet and {Abdikamalov}, Ernazar},
        title = "{Probing nuclear physics with supernova gravitational waves and machine learning}",
      journal = {Monthly Notices of the Royal Astronomical Society},
         year = 2024,
       volume = {529},
       number = {4},
        pages = {3582-3592},
          doi = {10.1093/mnras/stae714},
archivePrefix = {arXiv},
       eprint = {2310.15649},
 primaryClass = {astro-ph.HE}
}

@ARTICLE{Schneider17,
       author = {{Schneider}, A.~S. and {Roberts}, L.~F. and {Ott}, C.~D.},
        title = "{Open-source nuclear equation of state framework based on the liquid-drop model with Skyrme interaction}",
      journal = {Physical Review C},
         year = 2017,
       volume = {96},
       number = {6},
          eid = {065802},
        pages = {065802},
          doi = {10.1103/PhysRevC.96.065802},
archivePrefix = {arXiv},
       eprint = {1707.01527},
 primaryClass = {astro-ph.HE}
}

@ARTICLE{Margueron18,
       author = {{Margueron}, Jérôme and {Hoffmann Casali}, Rudiney and {Gulminelli}, Francesca},
        title = "{Equation of state for dense nucleonic matter from metamodeling. I. Foundational aspects}",
      journal = {Physical Review C},
         year = 2018,
       volume = {97},
       number = {2},
          eid = {025805},
        pages = {025805},
          doi = {10.1103/PhysRevC.97.025805},
archivePrefix = {arXiv},
       eprint = {1708.06894},
 primaryClass = {nucl-th}
}

@ARTICLE{Yasin20,
       author = {{Yasin}, Hannah and {Sch{\"a}fer}, Sabrina and {Arcones}, Almudena and {Schwenk}, Achim},
        title = "{Equation of State Effects in Core-Collapse Supernovae}",
      journal = {Physical Review Letters},
         year = 2020,
       volume = {124},
       number = {9},
          eid = {092701},
        pages = {092701},
          doi = {10.1103/PhysRevLett.124.092701},
archivePrefix = {arXiv},
       eprint = {1812.02002},
 primaryClass = {nucl-th}
}

@ARTICLE{Andersen21,
       author = {{Andersen}, Oliver Eggenberger and {Zha}, Shuai and {da Silva Schneider}, Andr{\'e} and {Betranhandy}, Aurore and {Couch}, Sean M. and {O'Connor}, Evan P.},
        title = "{Equation-of-state Dependence of Gravitational Waves in Core-collapse Supernovae}",
      journal = {The Astrophysical Journal},
         year = 2021,
       volume = {923},
       number = {2},
          eid = {201},
        pages = {201},
          doi = {10.3847/1538-4357/ac294c},
archivePrefix = {arXiv},
       eprint = {2106.09734},
 primaryClass = {astro-ph.HE}
}

@ARTICLE{Akhmetali26Toward,
       author = {{Akhmetali}, A. and {Abylkairov}, Y.~S. and {Zaidyn}, M. and {Sakan}, A. and {Zhunuskanov}, A. and {Ussipov}, N. and {Font}, J.~A. and {Torres-Forn{\'e}}, A. and {Abdikamalov}, E.},
        title = "{Toward more realistic machine-learning inference of the dense-matter equation of state from supernova gravitational waves}",
      journal = {Physical Review D},
         year = 2026,
        month = jul,
       volume = {114},
       number = {2},
          eid = {023053},
        pages = {023053},
          doi = {10.1103/h2b3-gdjx},
archivePrefix = {arXiv},
       eprint = {2603.27680},
 primaryClass = {astro-ph.HE},
       adsurl = {https://ui.adsabs.harvard.edu/abs/2026PhRvD.114b3053A}
}

@ARTICLE{Schneider19,
       author = {{Schneider}, A.~S. and {Roberts}, L.~F. and {Ott}, C.~D. and {O'Connor}, E.},
        title = "{Equation of state effects in the core collapse of a 20 -M$_{{\ensuremath{\odot}}}$ star}",
      journal = {Physical Review C},
         year = 2019,
        month = nov,
       volume = {100},
       number = {5},
          eid = {055802},
        pages = {055802},
          doi = {10.1103/PhysRevC.100.055802},
archivePrefix = {arXiv},
       eprint = {1906.02009},
 primaryClass = {astro-ph.HE},
       adsurl = {https://ui.adsabs.harvard.edu/abs/2019PhRvC.100e5802S}
}

@ARTICLE{Dimmelmeier02a,
       author = {{Dimmelmeier}, H. and {Font}, J.~A. and {M{\"u}ller}, E.},
        title = "{Relativistic simulations of rotational core collapse I. Methods, initial models, and code tests}",
      journal = {Astronomy and Astrophysics},
         year = 2002,
        month = jun,
       volume = {388},
        pages = {917-935},
          doi = {10.1051/0004-6361:20020563},
archivePrefix = {arXiv},
       eprint = {astro-ph/0204288},
 primaryClass = {astro-ph},
       adsurl = {https://ui.adsabs.harvard.edu/abs/2002A&A...388..917D}
}

@ARTICLE{Tews17,
       author = {{Tews}, Ingo and {Lattimer}, James M. and {Ohnishi}, Akira and {Kolomeitsev}, Evgeni E.},
        title = "{Symmetry Parameter Constraints from a Lower Bound on Neutron-matter Energy}",
      journal = {The Astrophysical Journal},
         year = 2017,
        month = oct,
       volume = {848},
       number = {2},
          eid = {105},
        pages = {105},
          doi = {10.3847/1538-4357/aa8db9},
archivePrefix = {arXiv},
       eprint = {1611.07133},
 primaryClass = {nucl-th},
       adsurl = {https://scixplorer.org/abs/2017ApJ...848..105T}
}

@ARTICLE{Hebeler10,
       author = {{Hebeler}, K. and {Lattimer}, J.~M. and {Pethick}, C.~J. and {Schwenk}, A.},
        title = "{Constraints on Neutron Star Radii Based on Chiral Effective Field Theory Interactions}",
      journal = {Physical Review Letters},
         year = 2010,
       volume = {105},
       number = {16},
          eid = {161102},
        pages = {161102},
          doi = {10.1103/PhysRevLett.105.161102},
archivePrefix = {arXiv},
       eprint = {1007.1746},
 primaryClass = {nucl-th}
}

@ARTICLE{Tews13,
       author = {{Tews}, I. and {Kr{\"u}ger}, T. and {Hebeler}, K. and {Schwenk}, A.},
        title = "{Neutron Matter at Next-to-Next-to-Next-to-Leading Order in Chiral Effective Field Theory}",
      journal = {Physical Review Letters},
         year = 2013,
       volume = {110},
       number = {3},
          eid = {032504},
        pages = {032504},
          doi = {10.1103/PhysRevLett.110.032504},
archivePrefix = {arXiv},
       eprint = {1206.0025},
 primaryClass = {nucl-th}
}

@ARTICLE{Gandolfi12,
       author = {{Gandolfi}, S. and {Carlson}, J. and {Reddy}, Sanjay},
        title = "{Maximum mass and radius of neutron stars, and the nuclear symmetry energy}",
      journal = {Physical Review C},
         year = 2012,
       volume = {85},
       number = {3},
          eid = {032801},
        pages = {032801},
          doi = {10.1103/PhysRevC.85.032801},
archivePrefix = {arXiv},
       eprint = {1101.1921},
 primaryClass = {nucl-th}
}

@ARTICLE{dimmelmeier:05MdM,
   author = {{Dimmelmeier}, H. and {Novak}, J. and {Font}, J.~A. and {Ib{\'a}{\~n}ez}, J.~M. and
	{M{\"u}ller}, E.},
    title = "{Combining spectral and shock-capturing methods: A new numerical approach for 3D relativistic core collapse simulations}",
  journal = {Physical Review D},
   eprint = {astro-ph/0407174},
     year = 2005,
    month = mar,
   volume = 71,
    pages = {064023},
      doi = {10.1103/PhysRevD.71.064023},
   adsurl = {http://adsabs.harvard.edu/cgi-bin/nph-bib_query?bibcode=2005PhRvD..71f4023D&db_key=AST}
}

@ARTICLE{woosley:07,
   author = {{Woosley}, S.~E. and {Heger}, A.},
        title = "{Nucleosynthesis and remnants in massive stars of solar metallicity}",
      journal = {Physics Reports},
         year = 2007,
        month = apr,
       volume = {442},
       number = {1-6},
        pages = {269-283},
          doi = {10.1016/j.physrep.2007.02.009},
archivePrefix = {arXiv},
       eprint = {astro-ph/0702176},
 primaryClass = {astro-ph},
       adsurl = {https://ui.adsabs.harvard.edu/abs/2007PhR...442..269W}
}

@ARTICLE{Blanchet90,
       author = {{Blanchet}, Luc and {Damour}, Thibault and {Sch{\"a}fer}, Gerhard},
        title = "{Post-Newtonian hydrodynamics and post-Newtonian gravitational wave generation for numerical relativity}",
      journal = {Monthly Notices of the Royal Astronomical Society},
         year = 1990,
       volume = {242},
        pages = {289-305}
}

@ARTICLE{Finn90,
       author = {{Finn}, Lee Samuel and {Evans}, Charles R.},
        title = "{Determining Gravitational Radiation from Newtonian Self-gravitating Systems}",
      journal = {The Astrophysical Journal},
         year = 1990,
       volume = {351},
        pages = {588-600},
          doi = {10.1086/168497}
}

@ARTICLE{Dimmelmeier02b,
       author = {{Dimmelmeier}, Harald and {Font}, Jos{\'e} A. and {M{\"u}ller}, Ewald},
        title = "{Relativistic simulations of rotational core collapse II. Collapse dynamics and gravitational radiation}",
      journal = {Astronomy and Astrophysics},
         year = 2002,
       volume = {393},
        pages = {523-542},
          doi = {10.1051/0004-6361:20021053},
archivePrefix = {arXiv},
       eprint = {astro-ph/0204289},
 primaryClass = {astro-ph}
}

@ARTICLE{Virtanen20,
  author  = {Virtanen, Pauli and Gommers, Ralf and Oliphant, Travis E. and
            Haberland, Matt and Reddy, Tyler and Cournapeau, David and
            Burovski, Evgeni and Peterson, Pearu and Weckesser, Warren and
            Bright, Jonathan and {van der Walt}, St{\'e}fan J. and
            Brett, Matthew and Wilson, Joshua and Millman, K. Jarrod and
            Mayorov, Nikolay and Nelson, Andrew R. J. and Jones, Eric and
            Kern, Robert and Larson, Eric and Carey, C J and
            Polat, {\.I}lhan and Feng, Yu and Moore, Eric W. and
            {VanderPlas}, Jake and Laxalde, Denis and Perktold, Josef and
            Cimrman, Robert and Henriksen, Ian and Quintero, E. A. and
            Harris, Charles R. and Archibald, Anne M. and
            Ribeiro, Ant{\^o}nio H. and Pedregosa, Fabian and
            {van Mulbregt}, Paul and {SciPy 1.0 Contributors}},
  title   = {{{SciPy} 1.0: Fundamental Algorithms for Scientific
            Computing in Python}},
  journal = {Nature Methods},
  year    = {2020},
  volume  = {17},
  pages   = {261--272},
  archivePrefix = {arXiv},
  eprint  = {1907.10121},
  doi     = {10.1038/s41592-019-0686-2},
}

@ARTICLE{adams13observing,
       author = {{Adams}, Scott M. and {Kochanek}, C.~S. and {Beacom}, John F. and {Vagins}, Mark R. and {Stanek}, K.~Z.},
        title = "{Observing the Next Galactic Supernova}",
      journal = {The Astrophysical Journal},
         year = 2013,
        month = dec,
       volume = {778},
       number = {2},
          eid = {164},
        pages = {164},
          doi = {10.1088/0004-637X/778/2/164},
archivePrefix = {arXiv},
       eprint = {1306.0559},
 primaryClass = {astro-ph.HE},
       adsurl = {https://ui.adsabs.harvard.edu/abs/2013ApJ...778..164A}
}

@ARTICLE{Ashton2019,
       author = {{Ashton}, Gregory and {H{\"u}bner}, Moritz and {Lasky}, Paul D. and {Talbot}, Colm and {Ackley}, Kendall and {Biscoveanu}, Sylvia and {Chu}, Qi and {Divakarla}, Atul and {Easter}, Paul J. and {Goncharov}, Boris and others},
        title = "{BILBY: A User-friendly Bayesian Inference Library for Gravitational-wave Astronomy}",
      journal = {The Astrophysical Journal Supplement Series},
         year = 2019,
        month = apr,
       volume = {241},
       number = {2},
          eid = {27},
        pages = {27},
          doi = {10.3847/1538-4365/ab06fc},
archivePrefix = {arXiv},
       eprint = {1811.02042},
 primaryClass = {astro-ph.IM},
       adsurl = {https://scixplorer.org/abs/2019ApJS..241...27A}
}

@ARTICLE{GWOSC_O4b,
       author = {{LIGO Scientific Collaboration} and {Virgo Collaboration} and {KAGRA Collaboration}},
        title = "{Open Data from LIGO, Virgo, and KAGRA through the Second Part of the Fourth Observing Run}",
      journal = {arXiv e-prints},
         year = 2026,
          eid = {arXiv:2605.27090},
        pages = {arXiv:2605.27090},
archivePrefix = {arXiv},
       eprint = {2605.27090},
 primaryClass = {gr-qc}
}

@ARTICLE{Speagle20,
       author = {{Speagle}, Joshua S.},
        title = "{DYNESTY: a dynamic nested sampling package for estimating Bayesian posteriors and evidences}",
      journal = {Monthly Notices of the Royal Astronomical Society},
         year = 2020,
       volume = {493},
       number = {3},
        pages = {3132-3158},
          doi = {10.1093/mnras/staa278},
archivePrefix = {arXiv},
       eprint = {1904.02180},
 primaryClass = {astro-ph.IM}
}

@ARTICLE{Skilling06,
       author = {{Skilling}, John},
        title = "{Nested sampling for general Bayesian computation}",
      journal = {Bayesian Analysis},
         year = 2006,
       volume = {1},
       number = {4},
        pages = {833-859},
          doi = {10.1214/06-BA127}
}

@ARTICLE{Lindblom08,
       author = {{Lindblom}, Lee and {Owen}, Benjamin J. and {Brown}, Duncan A.},
        title = "{Model waveform accuracy standards for gravitational wave data analysis}",
      journal = {Physical Review D},
         year = 2008,
       volume = {78},
          eid = {124020},
        pages = {124020},
          doi = {10.1103/PhysRevD.78.124020},
archivePrefix = {arXiv},
       eprint = {0809.3844},
 primaryClass = {gr-qc}
}

@ARTICLE{Heger05,
       author = {{Heger}, Alexander and {Woosley}, S.~E. and {Spruit}, H.~C.},
        title = "{Presupernova Evolution of Differentially Rotating Massive Stars Including Magnetic Fields}",
      journal = {The Astrophysical Journal},
         year = 2005,
       volume = {626},
        pages = {350-363},
          doi = {10.1086/429868},
archivePrefix = {arXiv},
       eprint = {astro-ph/0409422},
 primaryClass = {astro-ph}
}

@ARTICLE{SNEWS21,
       author = {{Al Kharusi}, S. and others},
        title = "{SNEWS 2.0: a next-generation supernova early warning system for multi-messenger astronomy}",
      journal = {New Journal of Physics},
         year = 2021,
       volume = {23},
       number = {3},
          eid = {031201},
        pages = {031201},
          doi = {10.1088/1367-2630/abde33},
archivePrefix = {arXiv},
       eprint = {2011.00035},
 primaryClass = {astro-ph.HE}
}

@ARTICLE{Beacom99,
       author = {{Beacom}, John F. and {Vogel}, P.},
        title = "{Can a supernova be located by its neutrinos?}",
      journal = {Physical Review D},
         year = 1999,
       volume = {60},
          eid = {033007},
        pages = {033007},
          doi = {10.1103/PhysRevD.60.033007},
archivePrefix = {arXiv},
       eprint = {astro-ph/9811350},
 primaryClass = {astro-ph}
}

@ARTICLE{Tomas03,
       author = {{Tom{\`a}s}, R. and {Semikoz}, D. and {Raffelt}, G.~G. and {Kachelrie{\ss}}, M. and {Dighe}, A.~S.},
        title = "{Supernova pointing with low- and high-energy neutrino detectors}",
      journal = {Physical Review D},
         year = 2003,
       volume = {68},
          eid = {093013},
        pages = {093013},
          doi = {10.1103/PhysRevD.68.093013},
archivePrefix = {arXiv},
       eprint = {hep-ph/0307050},
 primaryClass = {hep-ph}
}

@ARTICLE{Pagliaroli09,
       author = {{Pagliaroli}, G. and {Vissani}, F. and {Coccia}, E. and {Fulgione}, W.},
        title = "{Neutrinos from Supernovae as a Trigger for Gravitational Wave Search}",
      journal = {Physical Review Letters},
         year = 2009,
       volume = {103},
          eid = {031102},
        pages = {031102},
          doi = {10.1103/PhysRevLett.103.031102},
archivePrefix = {arXiv},
       eprint = {0903.1191},
 primaryClass = {hep-ph}
}

@ARTICLE{Halzen09,
       author = {{Halzen}, Francis and {Raffelt}, Georg G.},
        title = "{Reconstructing the supernova bounce time with neutrinos in IceCube}",
      journal = {Physical Review D},
         year = 2009,
       volume = {80},
          eid = {087301},
        pages = {087301},
          doi = {10.1103/PhysRevD.80.087301},
archivePrefix = {arXiv},
       eprint = {0908.2317},
 primaryClass = {astro-ph.HE}
}

@ARTICLE{Kachelriess05,
       author = {{Kachelrie{\ss}}, M. and {Tom{\`a}s}, R. and {Buras}, R. and {Janka}, H.-Th. and {Marek}, A. and {Rampp}, M.},
        title = "{Exploiting the neutronization burst of a galactic supernova}",
      journal = {Physical Review D},
         year = 2005,
       volume = {71},
          eid = {063003},
        pages = {063003},
          doi = {10.1103/PhysRevD.71.063003},
archivePrefix = {arXiv},
       eprint = {astro-ph/0412082},
 primaryClass = {astro-ph}
}

@ARTICLE{ott:07cqg,
       author = {{Ott}, C.~D. and {Dimmelmeier}, H. and {Marek}, A. and {Janka}, H. -T. and
         {Zink}, B. and {Hawke}, I. and {Schnetter}, E.},
        title = "{Rotating collapse of stellar iron cores in general relativity}",
      journal = {Classical and Quantum Gravity},
         year = 2007,
        month = jun,
       volume = {24},
       number = {12},
        pages = {S139-S154},
          doi = {10.1088/0264-9381/24/12/S10},
archivePrefix = {arXiv},
       eprint = {astro-ph/0612638},
 primaryClass = {astro-ph},
       adsurl = {https://ui.adsabs.harvard.edu/abs/2007CQGra..24S.139O}
}

@ARTICLE{mueller26review,
       author = {{M{\"u}ller}, Bernhard},
        title = "{Core-collapse supernovae and their gravitational wave signals: the status of theory and modeling}",
      journal = {Classical and Quantum Gravity},
         year = 2026,
        month = jul,
       volume = {43},
       number = {14},
          eid = {143001},
        pages = {143001},
          doi = {10.1088/1361-6382/ae8a08},
archivePrefix = {arXiv},
       eprint = {2603.24243},
 primaryClass = {astro-ph.HE},
       adsurl = {https://scixplorer.org/abs/2026CQGra..43n3001M}
}

@ARTICLE{radice:19gw,
       author = {{Radice}, David and {Morozova}, Viktoriya and {Burrows}, Adam and
         {Vartanyan}, David and {Nagakura}, Hiroki},
        title = "{Characterizing the Gravitational Wave Signal from Core-collapse Supernovae}",
      journal = {ApJL},
         year = 2019,
        month = may,
       volume = {876},
       number = {1},
          eid = {L9},
        pages = {L9},
          doi = {10.3847/2041-8213/ab191a},
archivePrefix = {arXiv},
       eprint = {1812.07703},
 primaryClass = {astro-ph.HE},
       adsurl = {https://ui.adsabs.harvard.edu/abs/2019ApJ...876L...9R}
}

@ARTICLE{Kashiwagi24,
       author = {{Kashiwagi}, Y. and {Abe}, K. and {Bronner}, C. and others},
        title = "{Performance of SK-Gd's Upgraded Real-time Supernova Monitoring System}",
      journal = {The Astrophysical Journal},
         year = 2024,
       volume = {970},
       number = {1},
          eid = {93},
        pages = {93},
          doi = {10.3847/1538-4357/ad4d8e},
archivePrefix = {arXiv},
       eprint = {2403.06760},
 primaryClass = {astro-ph.HE}
}

@ARTICLE{Szczepanczyk21,
       author = {{Szczepa{\'n}czyk}, Marek and {Antelis}, Javier and {Benjamin}, Michael and {Cavagli{\`a}}, Marco and {Gondek-Rosi{\'n}ska}, Dorota and {Hansen}, Travis and others},
        title = "{Detecting and reconstructing gravitational waves from the next Galactic core-collapse supernova in the Advanced Detector Era}",
      journal = {Physical Review D},
         year = 2021,
       volume = {104},
       number = {10},
          eid = {102002},
        pages = {102002},
          doi = {10.1103/PhysRevD.104.102002},
archivePrefix = {arXiv},
       eprint = {2104.06462},
 primaryClass = {astro-ph.HE}
}

@ARTICLE{Abbott20SN,
       author = {{Abbott}, B.~P. and others},
        title = "{Optically targeted search for gravitational waves emitted by core-collapse supernovae during the first and second observing runs of Advanced LIGO and Advanced Virgo}",
      journal = {Physical Review D},
         year = 2020,
       volume = {101},
       number = {8},
          eid = {084002},
        pages = {084002},
          doi = {10.1103/PhysRevD.101.084002},
archivePrefix = {arXiv},
       eprint = {1908.03584},
 primaryClass = {astro-ph.HE}
}

@ARTICLE{BlandHawthorn16,
       author = {{Bland-Hawthorn}, Joss and {Gerhard}, Ortwin},
        title = "{The Galaxy in Context: Structural, Kinematic, and Integrated Properties}",
      journal = {Annual Review of Astronomy and Astrophysics},
         year = 2016,
       volume = {54},
        pages = {529-596},
          doi = {10.1146/annurev-astro-081915-023441},
archivePrefix = {arXiv},
       eprint = {1602.07702},
 primaryClass = {astro-ph.GA}
}

@ARTICLE{Harris20,
       author = {{Harris}, Charles R. and {Millman}, K. Jarrod and {van der Walt}, St{\'e}fan J. and others},
        title = "{Array programming with NumPy}",
      journal = {Nature},
         year = 2020,
       volume = {585},
       number = {7825},
        pages = {357-362},
          doi = {10.1038/s41586-020-2649-2},
archivePrefix = {arXiv},
       eprint = {2006.10256},
 primaryClass = {cs.MS}
}

@INPROCEEDINGS{McKinney10,
       author = {{McKinney}, Wes},
        title = "{Data Structures for Statistical Computing in Python}",
    booktitle = {Proceedings of the 9th Python in Science Conference},
       editor = {{van der Walt}, St{\'e}fan and {Millman}, Jarrod},
         year = 2010,
        pages = {56-61},
          doi = {10.25080/Majora-92bf1922-00a}
}

@ARTICLE{Hunter07,
       author = {{Hunter}, John D.},
        title = "{Matplotlib: A 2D Graphics Environment}",
      journal = {Computing in Science and Engineering},
         year = 2007,
       volume = {9},
       number = {3},
        pages = {90-95},
          doi = {10.1109/MCSE.2007.55}
}

@ARTICLE{Powell26ImpactP,
       author = {{Powell}, Jade and {M{\"u}ller}, Bernhard},
        title = "{Impact of the nuclear equation of state on the explodability of massive stars}",
      journal = {\prd},
         year = 2026,
        month = jul,
       volume = {114},
       number = {2},
          eid = {023003},
        pages = {023003},
          doi = {10.1103/xlzf-k5wg},
archivePrefix = {arXiv},
       eprint = {2510.20076},
 primaryClass = {astro-ph.HE},
       adsurl = {https://scixplorer.org/abs/2026PhRvD.114b3003P}
}

@article{PastorMarcos24,
  author  = {Pastor-Marcos, Carlos and Cerd\'a-Dur\'an, Pablo and Walker, Daniel and Torres-Forn\'e, Alejandro and Abdikamalov, Ernazar and Richers, Sherwood and Font, Jos\'e A.},
  title   = {Bayesian inference from gravitational waves in fast-rotating, core-collapse supernovae},
  journal = {Phys. Rev. D},
  volume  = {109},
  pages   = {063028},
  year    = {2024},
  eprint  = {2308.03456},
  archivePrefix = {arXiv},
  doi     = {10.1103/PhysRevD.109.063028}
}

@ARTICLE{Waskom21,
       author = {{Waskom}, Michael L.},
        title = "{seaborn: statistical data visualization}",
      journal = {Journal of Open Source Software},
         year = 2021,
       volume = {6},
       number = {60},
          eid = {3021},
        pages = {3021},
          doi = {10.21105/joss.03021}
}

@ARTICLE{Akhmetali26EOS,
       author = {{Akhmetali}, A. and {Abylkairov}, Y.~S. and {Font}, J.~A. and {Zanolin}, M. and {Abdikamalov}, E.},
        title = "{Equation of State Classification of Core-Collapse Supernovae with a Network of Gravitational-Wave Detectors}",
      journal = {arXiv e-prints},
         year = 2026,
        month = oct,
          eid = {arXiv:2610.16130},
        pages = {arXiv:2610.16130},
          doi = {10.48550/arXiv.2610.16130},
archivePrefix = {arXiv},
       eprint = {2610.16130},
 primaryClass = {astro-ph.HE},
       adsurl = {https://ui.adsabs.harvard.edu/abs/2026arXiv261016130A}
}

@article{Abylkairov2025assessing,
       author = {{Abylkairov}, Y.~S. and {Edwards}, M.~C. and {Ostrikov}, A. and {Tleukhanov}, Y. and {Torres-Forn{\'e}}, A. and {Cerd{\'a}-Dur{\'a}n}, P. and {Font}, J.~A. and {Szczepa{\'n}czyk}, M.~J. and {Abdikamalov}, E.},
        title = "{Assessing the distance for probing the nuclear equation of state with supernova gravitational waves}",
      journal = {\prd},
         year = 2025,
        month = dec,
       volume = {112},
       number = {12},
          eid = {123056},
        pages = {123056},
          doi = {10.1103/6k2y-jps5},
archivePrefix = {arXiv},
       eprint = {2510.15102},
 primaryClass = {astro-ph.HE},
       adsurl = {https://ui.adsabs.harvard.edu/abs/2025PhRvD.112l3056A}
}

@ARTICLE{Abylkairov24Evaluating,
       author = {{Abylkairov}, Y. Sultan and {Edwards}, Matthew C. and {Orel}, Daniil and {Mitra}, Ayan and {Shukirgaliyev}, Bekdaulet and {Abdikamalov}, Ernazar},
        title = "{Evaluating machine learning models for supernova gravitational wave signal classification}",
      journal = {Machine Learning: Science and Technology},
         year = 2024,
        month = dec,
       volume = {5},
       number = {4},
          eid = {045077},
        pages = {045077},
          doi = {10.1088/2632-2153/ada33a},
archivePrefix = {arXiv},
       eprint = {2409.14508},
 primaryClass = {astro-ph.HE},
       adsurl = {https://ui.adsabs.harvard.edu/abs/2024MLS&T...5d5077A}
}

@ARTICLE{Sakan26Entropy,
       author = {{Sakan}, Aknur and {Ussipov}, Nurzhan and {Sultan Abylkairov}, Y. and {Zaidyn}, Marat and {Zhunuskanov}, Alisher and {Akhmetali}, Almat and {Font}, Jos{\'e} A. and {Edwards}, Matthew C. and {Abdikamalov}, Ernazar},
        title = "{Entropy-based classification of core-collapse supernova gravitational waves for nuclear equation-of-state inference}",
      journal = {Classical and Quantum Gravity},
         year = 2026,
        month = nov,
       volume = {43},
       number = {21},
          eid = {215027},
        pages = {215027},
          doi = {10.1088/1361-6382/aebc03},
archivePrefix = {arXiv},
       eprint = {2511.08010},
 primaryClass = {astro-ph.HE},
       adsurl = {https://scixplorer.org/abs/2026CQGra..43u5027S}
}

@ARTICLE{Moore14,
       author = {{Moore}, Christopher J. and {Gair}, Jonathan R.},
        title = "{Novel Method for Incorporating Model Uncertainties into Gravitational Wave Parameter Estimates}",
      journal = {Physical Review Letters},
         year = 2014,
       volume = {113},
          eid = {251101},
        pages = {251101},
          doi = {10.1103/PhysRevLett.113.251101},
archivePrefix = {arXiv},
       eprint = {1412.3657},
 primaryClass = {gr-qc}
}

@ARTICLE{Doctor17,
       author = {{Doctor}, Zoheyr and {Farr}, Ben and {Holz}, Daniel E. and {P{\"u}rrer}, Michael},
        title = "{Statistical Gravitational Waveform Models: What to Simulate Next?}",
      journal = {Physical Review D},
         year = 2017,
       volume = {96},
       number = {12},
          eid = {123011},
        pages = {123011},
          doi = {10.1103/PhysRevD.96.123011},
archivePrefix = {arXiv},
       eprint = {1706.05408},
 primaryClass = {astro-ph.HE}
}

@ARTICLE{Segerlund21,
       author = {{Segerlund}, Manne and {O'Sullivan}, Erin and {O'Connor}, Evan},
        title = "{Measuring the distance and mass of galactic core-collapse supernovae using neutrinos}",
      journal = {arXiv e-prints},
         year = 2021,
        month = jan,
          eid = {arXiv:2101.10624},
        pages = {arXiv:2101.10624},
          doi = {10.48550/arXiv.2101.10624},
archivePrefix = {arXiv},
       eprint = {2101.10624},
 primaryClass = {astro-ph.HE},
       adsurl = {https://scixplorer.org/abs/2021arXiv210110624S}
}

@article{GaiaDR3,
  author  = {{Gaia Collaboration} and Vallenari, A. and Brown, A. G. A. and Prusti, T. and others},
  title   = {{Gaia Data Release 3. Summary of the content and survey properties}},
  journal = {Astron. Astrophys.},
  volume  = {674},
  pages   = {A1},
  year    = {2023},
  eprint  = {2208.00211},
  archivePrefix = {arXiv},
  doi     = {10.1051/0004-6361/202243940}
}

@article{BailerJones21,
  author  = {Bailer-Jones, C. A. L. and Rybizki, J. and Fouesneau, M. and Demleitner, M. and Andrae, R.},
  title   = {{Estimating Distances from Parallaxes. V. Geometric and Photogeometric Distances to 1.47 Billion Stars in Gaia Early Data Release 3}},
  journal = {Astron. J.},
  volume  = {161},
  pages   = {147},
  year    = {2021},
  eprint  = {2012.05220},
  archivePrefix = {arXiv},
  doi     = {10.3847/1538-3881/abd806}
}

\clearpage
\section*{Supplemental Material}
\label{sec:supplemental}

\setcounter{equation}{0}
\setcounter{figure}{0}
\setcounter{table}{0}
\renewcommand{\theequation}{S\arabic{equation}}
\renewcommand{\thefigure}{S\arabic{figure}}
\renewcommand{\thetable}{S\arabic{table}}
\subsection{Parametrized nuclear equations of state}
\label{sec:eos}

We use the parametrized nuclear equation of state (EOS) framework of~\citet{Schneider19}, based on a liquid-drop description of nuclear matter~\citep{Schneider17}. The framework describes the bulk properties of nuclear matter in terms of eight parameters: the nucleon effective mass $m^\star$, neutron-proton effective-mass splitting $\Delta m^\star$, symmetry energy $\varepsilon_{\rm sym}$, symmetry-energy slope $L_{\rm sym}$, nuclear incompressibility $K_{\rm sat}$, symmetry-energy curvature $K_{\rm sym}$, and the pressures of symmetric nuclear matter and pure neutron matter, $P_{\rm SNM}$ and $P_{\rm PNM}$, respectively. The effective mass $m^\star$ is evaluated for neutrons in symmetric nuclear matter at the nuclear saturation density $n_{\rm sat}$, and the pressures $P_{\rm SNM}$ and $P_{\rm PNM}$ are evaluated at $4n_{\rm sat}$.

We construct four EOS families, denoted by $S_M$, $S_S$, $S_K$, and $S_P$. Each family varies two parameters while keeping the remaining six fixed at their reference values. The reference value $\theta_0$ and standard deviation $\sigma_\theta$ adopted for each parameter are listed in Table~\ref{tab:eos_parameters}.

\begin{table}[h]
    \centering
    \caption{
    Nuclear matter parameters varied in the four EOS families, following~\citet{Schneider19}.
    The table gives the reference value $\theta_0$ and standard deviation $\sigma_\theta$. Each parameter is varied over the interval $\theta_0\pm2\sigma_\theta$. The effective mass $m^\star$ is evaluated at $n_{\rm sat}$, and the pressures at $4n_{\rm sat}$.
    }
    \label{tab:eos_parameters}
    \begin{tabular}{llcc}
    \toprule
    Set & Parameter & $\theta_0\pm\sigma_\theta$ & Units \\
    \midrule
    $S_M$ & $m^\star$                   & $0.75\pm0.10$   & $m_n$ \\
          & $\Delta m^\star$            & $0.10\pm0.10$   & $m_n$ \\
    \midrule
    $S_S$ & $\varepsilon_{\rm sym}$ & $32\pm2$        & MeV \\
          & $L_{\rm sym}$           & $45\pm7.5$      & MeV \\
    \midrule
    $S_K$ & $K_{\rm sat}$           & $230\pm15$      & MeV \\
          & $K_{\rm sym}$           & $-100\pm100$    & MeV \\
    \midrule
    $S_P$ & $P_{\rm SNM}$           & $125\pm12.5$    & MeV\,fm$^{-3}$ \\
          & $P_{\rm PNM}$           & $200\pm20$      & MeV\,fm$^{-3}$ \\
    \bottomrule
    \end{tabular}
\end{table}

Each family samples a regular $5\times5$ grid in its parameter pair, with the values $\theta_0$, $\theta_0\pm\sigma_\theta$, and $\theta_0\pm2\sigma_\theta$ for each parameter. The four families share a common reference EOS, giving 97 distinct EOSs in total. Since only the $S_S$ family varies $\varepsilon_{\rm sym}$ and $L_{\rm sym}$, the models of the other three families all retain the reference values $\varepsilon_{\rm sym}=32$ MeV and $L_{\rm sym}=45$ MeV.

The reference values and standard deviations are adopted from~\citet{Schneider19}, where they are based mainly on the compilation of empirical nuclear matter parameters of~\citet{Margueron18}, restricted to ranges that support $2\,M_\odot$ neutron stars. The reasoning behind each value is discussed in detail in~\citet{Schneider19}. Since the symmetry-energy parameters are most directly constrained by neutron-matter calculations, we compare the $S_S$ family with these constraints below.

\begin{figure}[t]
    \centering
    \includegraphics[width=\linewidth]{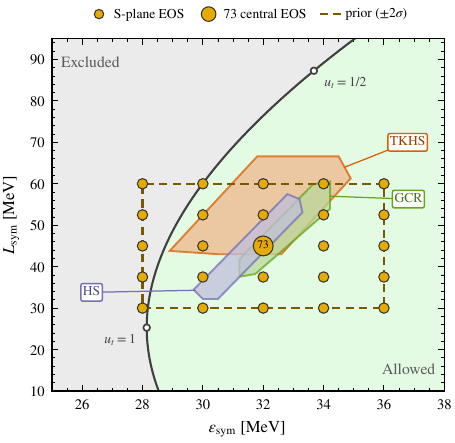}
    \caption{
    Distribution of the 97 EOS models in the $(\varepsilon_{\rm sym},L_{\rm sym})$ plane. The small markers show the 24 non-central models of the $S_S$ family, while the large marker at $(32,45)$ MeV represents the 73 models located at the reference point, comprising the common reference EOS and the non-central models of the $S_M$, $S_K$, and $S_P$ families. The dashed rectangle indicates the explored $\pm2\sigma$ range. The solid curve shows the unitary-gas lower bound of~\citet{Tews17}, with the green and gray shading denoting the allowed and excluded regions, respectively. Each point on the bound corresponds to a density dependence of the symmetry energy that touches the bound at a density $n_t$, and $u_t=n_t/n_{\rm sat}$ denotes this density in units of the saturation density. The open circles mark $u_t=1$, which sets the minimum allowed $\varepsilon_{\rm sym}$, and $u_t=1/2$, an approximate limit of validity of the underlying density expansion. The shaded polygons show the ranges from chiral effective field theory, HS~\citep{Hebeler10} and TKHS~\citep{Tews13}, and from quantum Monte Carlo calculations, GCR~\citep{Gandolfi12}.}
    \label{fig:eos_constraints}
\end{figure}

Figure~\ref{fig:eos_constraints} places the EOS models in the $(\varepsilon_{\rm sym},L_{\rm sym})$ plane and compares their distribution with existing constraints. These include the lower bound on the symmetry energy derived from the unitary-gas limit of neutron matter~\citep{Tews17}, together with the ranges obtained from chiral effective field theory~\citep{Hebeler10,Tews13} and quantum Monte Carlo calculations of neutron matter~\citep{Gandolfi12}. Most models lie within the allowed region, and the reference EOS lies within all three theoretical ranges. The models with $\varepsilon_{\rm sym}=28$ MeV fall in or at the edge of the excluded region, as the $\pm2\sigma$ grid extends beyond the lower bound on $\varepsilon_{\rm sym}$.

\subsection{Core-collapse supernova simulations}
\label{sec:simulations}

We obtain the gravitational-wave (GW) signals from axisymmetric core-collapse supernova (CCSN) simulations performed with the general-relativistic hydrodynamics code \texttt{CoCoNuT}~\citep{Dimmelmeier02a,dimmelmeier:05MdM}. All simulations use the $12\,M_\odot$ progenitor of~\citet{woosley:07}, with the EOS models described above and a range of initial rotation profiles.

The initial angular velocity is prescribed by
\begin{equation}
    \Omega(\varpi)=
    \frac{\Omega_0}{1+(\varpi/A)^2},
    \label{eq:rotation}
\end{equation}
where $\varpi$ is the cylindrical radius, $\Omega_0$ is the central angular velocity, and $A$ controls the degree of differential rotation. We consider $A=300$, $467$, $634$, $1268$, and $10000$ km, with $\Omega_0$ ranging from $1$ to $9.5$ rad s$^{-1}$ in increments of $0.5$ rad s$^{-1}$.

The full simulation catalog comprises 4904 models. We characterize the rotation at core bounce by the ratio of rotational kinetic energy to gravitational binding energy, $T/|W|$. We select the 2135 models with $0.02\leq T/|W|\leq0.06$ for the present analysis, corresponding to 22 rotational configurations for each EOS, with one additional configuration satisfying the selection criterion for a single EOS. These rapidly rotating configurations produce pronounced bounce signals, for which the imprint of the EOS on the waveform is strongest.

We extract the GW emission using the mass-quadrupole formalism~\citep{Blanchet90,Finn90}, as implemented in \texttt{CoCoNuT}~\citep{Dimmelmeier02b}. Axisymmetry implies that only the plus polarization is nonzero, $h_\times=0$. The observed amplitude of the plus polarization depends on the inclination $\Theta$ between the rotation axis and the line of sight, with $h_+\propto\sin^2\Theta$.

\subsection{Waveform surrogate}
\label{sec:surrogate}

Computing numerical CCSN waveforms throughout the parameter space required for Bayesian inference is computationally prohibitive. We therefore construct a waveform surrogate using radial basis function (RBF) interpolation. The surrogate approximates the numerical waveform as a continuous function of the EOS and rotational parameters,
\begin{equation}
    h(t;\bm{\theta})\simeq
    \widetilde{h}(t;\bm{\theta}),
    \label{eq:surrogate}
\end{equation}
where $h(t;\bm{\theta})$ and $\widetilde{h}(t;\bm{\theta})$ denote the numerical and interpolated waveforms, respectively. The parameter vector $\bm{\theta}$ has ten components: the eight EOS parameters, $T/|W|$, and $\log_{10}A$. The surrogate output is the rescaled strain $Dh_+$, where $D$ is the source distance, sampled at 8192 Hz from $-2$ to $6$ ms relative to core bounce.

We use the \texttt{RBFInterpolator} class of \texttt{SciPy}~\citep{Virtanen20} with a thin-plate spline kernel, a linear polynomial term, and a smoothing parameter of $0.1$. The interpolator combines the available numerical waveforms according to their distances in parameter space, so the scaling of each coordinate determines its influence on the interpolation. We center each EOS parameter on its reference value $\theta_0$ and divide it by $\sigma_\theta$ (Table~\ref{tab:eos_parameters}). The rotational inputs $T/|W|$ and $\log_{10}A$ are standardized and then up-weighted by factors of 8 and 6, respectively, with the weights selected by leave-one-EOS-out cross-validation on the training set. Since the waveform depends much more strongly on rotation than on the EOS parameters, this weighting causes the interpolant to combine waveforms with the same rotational configuration from neighboring EOSs, rather than waveforms with different rotational configurations. It reduces the mismatch for the held-out EOSs by approximately a factor of two.

To assess the ability of the surrogate to interpolate across EOS configurations, we exclude eight EOS models from the training set. We hold out two EOSs from each of the four families, located at $(-\sigma_\theta,+\sigma_\theta)$ and $(+\sigma_\theta,-\sigma_\theta)$ in the corresponding parameter plane. Each held-out EOS includes all 22 rotational configurations, giving 176 validation waveforms. The surrogate is trained on the remaining 1959 waveforms from 89 EOSs.

\begin{figure}[t]
    \centering
    \includegraphics[width=\linewidth]{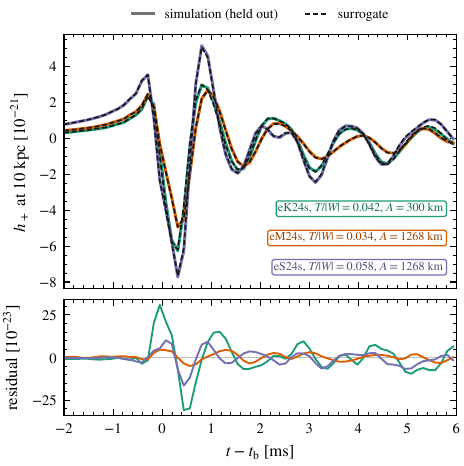}
    \caption{
    Numerical and surrogate GW waveforms for three held-out models. The upper panel shows the strain $h_+$ at a distance of 10 kpc for models from the $S_K$ family ($T/|W|=0.042$, $A=300$ km), the $S_M$ family ($T/|W|=0.034$, $A=1268$ km), and the $S_S$ family ($T/|W|=0.058$, $A=1268$ km). Colored solid curves show the simulations, and black dashed curves show the surrogate. The lower panel shows the residuals between the two. Time is measured relative to core bounce $t_{\rm b}$.
    }
    \label{fig:surrogate_waveforms}
\end{figure}

Figure~\ref{fig:surrogate_waveforms} compares the numerical and surrogate waveforms for three representative held-out models. The surrogate reproduces the bounce peak and the subsequent proto-neutron star (PNS) oscillations. The residuals are largest around the bounce peak, where they reach approximately 5\% of the peak amplitude, and decrease during the post-bounce oscillations.

We quantify the interpolation accuracy using the mismatch
\begin{equation}
    \epsilon =
    1-
    \frac{(h|\widetilde{h})}
    {\sqrt{(h|h)(\widetilde{h}|\widetilde{h})}},
    \label{eq:mismatch}
\end{equation}
where $h$ and $\widetilde{h}$ denote the numerical and surrogate waveforms, respectively. The noise-weighted inner product is
\begin{equation}
    (a|b)=4\,{\rm Re}
    \int_{f_{\rm min}}^{f_{\rm max}}
    \frac{\widetilde{a}^{*}(f)\widetilde{b}(f)}
    {S_n(f)}\,df,
    \label{eq:inner}
\end{equation}
where $\widetilde{a}(f)$ and $\widetilde{b}(f)$ are the Fourier transforms of the time-domain waveforms, and $S_n(f)$ is the one-sided noise power spectral density. For the validation, we adopt the Advanced LIGO O4 high-sensitivity noise curve with $f_{\rm min}=20$ Hz and $f_{\rm max}=4000$ Hz. The waveforms are zero-padded to a duration of 1 s, giving a frequency resolution of 1 Hz. We do not maximize the overlap over time or phase shifts, since the bounce time is treated as a model parameter in the inference. The resulting mismatches are therefore conservative.

\begin{figure}[t]
    \centering
    \includegraphics[width=\linewidth]{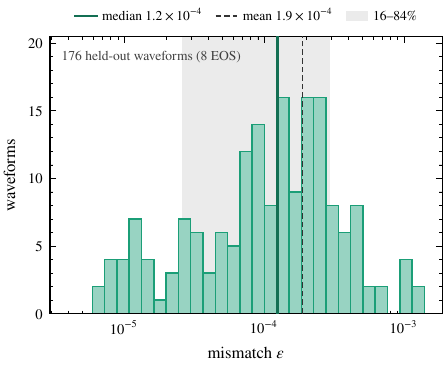}
    \caption{
    Distribution of mismatches between numerical and surrogate waveforms for the 176 held-out waveforms of the eight validation EOSs. The solid and dashed vertical lines indicate the median ($1.2\times10^{-4}$) and mean ($1.9\times10^{-4}$), respectively. The shaded region marks the 16--84\% interval, $[2.6\times10^{-5},\,3.0\times10^{-4}]$.
    }
    \label{fig:mismatch_hist}
\end{figure}

Figure~\ref{fig:mismatch_hist} shows the mismatch distribution for the 176 held-out waveforms. We find a median mismatch of $1.2\times10^{-4}$ and a mean of $1.9\times10^{-4}$, with a 16--84\% interval of $[2.6\times10^{-5},\,3.0\times10^{-4}]$. The largest mismatch is $1.4\times10^{-3}$, indicating that the accuracy of the surrogate varies across the parameter space.

\subsection{Accuracy of the waveform surrogate}
\label{sec:surrogate_accuracy}

The reliability of the inferred nuclear matter constraints depends on the accuracy of the waveform surrogate used in the Bayesian analysis. Since the surrogate interpolates between a finite catalog of numerical CCSN simulations, interpolation errors may introduce systematic uncertainties in the recovered parameters. We therefore assess its accuracy over the range of SNRs expected for Galactic CCSNe and examine the implications for observations with future, more sensitive detectors.

\begin{figure}[htbp!]
    \centering
    \includegraphics[width=\linewidth]{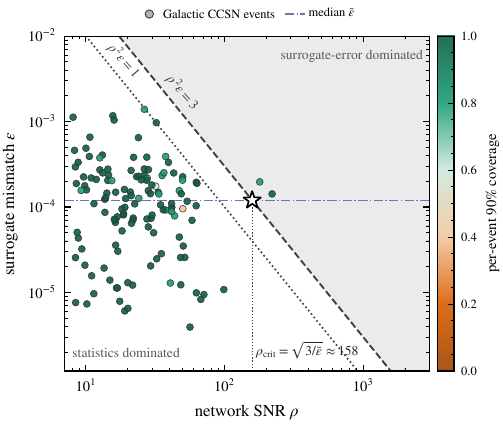}
    \caption{
    Accuracy of the waveform surrogate as a function of network SNR $\rho$ for the analyzed Galactic CCSN events. Each point represents an individual event, with its color indicating the empirical 90\% posterior coverage. The horizontal dash-dotted line marks the median mismatch over the analyzed events, $\bar{\epsilon}=1.2\times10^{-4}$. The dotted and dashed curves correspond to the reference criteria $\rho^2\epsilon=1$ and $\rho^2\epsilon=3$, respectively. The vertical dotted line indicates the characteristic SNR $\rho_{\rm crit}=\sqrt{3/\bar{\epsilon}}\simeq158$.
    }
    \label{fig:surrogate}
\end{figure}

Figure~\ref{fig:surrogate} shows the mismatch, defined in Eq.~\eqref{eq:mismatch}, as a function of network SNR for the analyzed events. The median mismatch over these events is $\bar{\epsilon}=1.2\times10^{-4}$, although individual events exhibit noticeable scatter. For small waveform errors, the noise-weighted squared waveform error is approximately $2\rho^2\epsilon$~\citep{Lindblom08}. We therefore consider $\rho^2\epsilon=1$ and $\rho^2\epsilon=3$ as reference criteria for assessing the potential significance of surrogate inaccuracies relative to statistical uncertainties. These criteria indicate when waveform errors may become relevant but do not, by themselves, determine the magnitude of parameter-estimation biases.

At lower SNRs, statistical uncertainties generally dominate, making the impact of interpolation errors less significant. As the SNR increases, however, even small waveform discrepancies can become important and potentially bias parameter estimates. Using the median mismatch, the characteristic SNR corresponding to the stronger criterion is
\begin{equation}
    \rho_{\rm crit} =
    \sqrt{\frac{3}{\bar{\epsilon}}}
    \simeq 158.
    \label{eq:rho_crit}
\end{equation}
This value exceeds the SNR of all but two events in our simulated Galactic population, including the representative event considered in Fig.~\ref{fig:corner}.

The color scale in Fig.~\ref{fig:surrogate} shows the empirical 90\% posterior coverage. We define it as the fraction of one-dimensional marginalized posteriors, obtained with the Bayesian analysis described below, whose equal-tailed 90\% credible interval (5th--95th percentiles) contains the injected value. For a single event, the fraction is taken over the five parameters $m^\star$, $\varepsilon_{\rm sym}$, $L_{\rm sym}$, $K_{\rm sat}$, and $K_{\rm sym}$, while for a set of events it is taken over all event--parameter pairs. The generally high values in Fig.~\ref{fig:surrogate} provide an additional indication that the surrogate yields reliable parameter constraints over the considered SNR range. Nevertheless, the scatter in mismatch demonstrates that the impact of waveform errors is event-dependent and cannot be characterized by the median mismatch alone.

Overall, the waveform surrogate provides sufficient accuracy for parameter estimation at the SNRs considered in this work, with statistical uncertainties generally dominating over interpolation errors. However, the substantially higher SNRs expected for third-generation (3G) detectors will make waveform-modeling systematics increasingly important. One approach is to reduce the surrogate errors, which raises $\rho_{\rm crit}$ as $\bar{\epsilon}^{-1/2}$. An alternative is to account for the surrogate uncertainty in the likelihood, for example by marginalizing over interpolation errors estimated from the held-out waveforms~\citep{Moore14,Doctor17}. This prevents the posteriors from becoming over-confident at high SNRs, at the cost of broader constraints when the surrogate error exceeds the statistical uncertainty.

\subsection{Galactic CCSN population and detector response}
\label{sec:population}

We construct a synthetic population of 176 Galactic CCSNe, one for each waveform of the eight EOSs held out from the surrogate training. The injected signals are therefore not part of the training set.

We assume that CCSN progenitors trace the young stellar population of the Galactic thin disk and adopt the double-exponential density profile of~\citet{adams13observing},
\begin{equation}
    \rho(R,z)\propto
    \exp\left(-\frac{R}{R_d}\right)
    \exp\left(-\frac{|z|}{H}\right),
    \label{eq:disc}
\end{equation}
where $R$ is the Galactocentric cylindrical radius and $z$ is the height above the Galactic mid-plane. We use their scale length $R_d=2.9$ kpc and scale height $H=95$ pc, and truncate the disk at $R_{\rm out}=15$ kpc. For the position of the Sun, we adopt a Galactocentric radius $R_\odot=8.2$ kpc and a height $z_\odot=25$ pc above the mid-plane~\citep{BlandHawthorn16}. We sample the source positions from Eq.~\eqref{eq:disc} and convert them into distances and Galactic coordinates $(\ell,b)$ relative to the Sun. Source inclinations are drawn from an isotropic distribution, $p(\Theta)\propto\sin\Theta$.

For each source, we rescale the waveform according to its distance and use the \texttt{Bilby} injection framework~\citep{Ashton2019} to generate the detector responses. The strain measured by detector $k$ is given by
\begin{equation}
    h_k(t)=F^k_+h_+(t-\Delta t_k)
    +F^k_\times h_\times(t-\Delta t_k),
    \label{eq:response}
\end{equation}
where $F^k_+$ and $F^k_\times$ are the antenna pattern functions and $\Delta t_k$ is the arrival-time delay relative to the geocenter. Since our axisymmetric waveforms contain only the plus polarization ($h_\times=0$), the detector response is determined entirely by $F^k_+$.

We consider the HLV network, comprising the two Advanced LIGO detectors at Hanford (H) and Livingston (L) and Advanced Virgo (V). We inject the signals into real detector noise from the second part of the fourth observing run (O4b), obtained from the Gravitational Wave Open Science Center~\citep{GWOSC_O4b}. We use the HLV strain data, downsampled from 16384 Hz to 8192 Hz, and retain only times at which all three detectors pass the \texttt{BURST\_CAT2} data-quality criteria and contain no hardware injections. From these data, we select eight 4096-s blocks of coincident HLV data, spaced evenly between April 2024 and January 2025 to sample different noise states.

Each event is assigned its own 1-s segment of noise, with the core bounce at the center of the segment. The segment start times are random whole seconds within a block, separated by at least 3 s. For each event and detector, we estimate the noise power spectral density from 128 s of off-source data ending 2 s before the analysis segment. We use a median Welch average over non-overlapping 1-s segments with Tukey windows (shape parameter 0.4), which gives a frequency resolution of 1 Hz. To exclude non-Gaussian transients, we reject segments in which the whitened data in the 20--2048 Hz band exceed $6\sigma$ in any detector. In the retained segments, the largest whitened excursion is $5.9\sigma$, with a median of $4.3\sigma$.

The network SNR is calculated as
\begin{equation}
    \rho_{\rm net}=
    \left(\sum_{k=1}^{N_{\rm det}}\rho_k^2\right)^{1/2},
    \label{eq:snr}
\end{equation}
where $N_{\rm det}$ is the number of detectors and $\rho_k$ is the optimal matched-filter SNR in detector $k$. We adopt $\rho_{\rm net}=8$ as the detection threshold. With this criterion, 132 of the 176 simulated Galactic sources are above threshold.

We note that this is a nominal threshold, whereas burst searches set detection thresholds from the noise-only background and typically require SNRs of approximately 10--25 for Galactic CCSNe~\citep{Abbott20SN,Szczepanczyk21}. Since meaningful constraints are obtained only at $\rho\gtrsim18$, a higher threshold would not change our conclusions.

\begin{figure*}[t!]
    \centering
    \includegraphics[width=\textwidth]{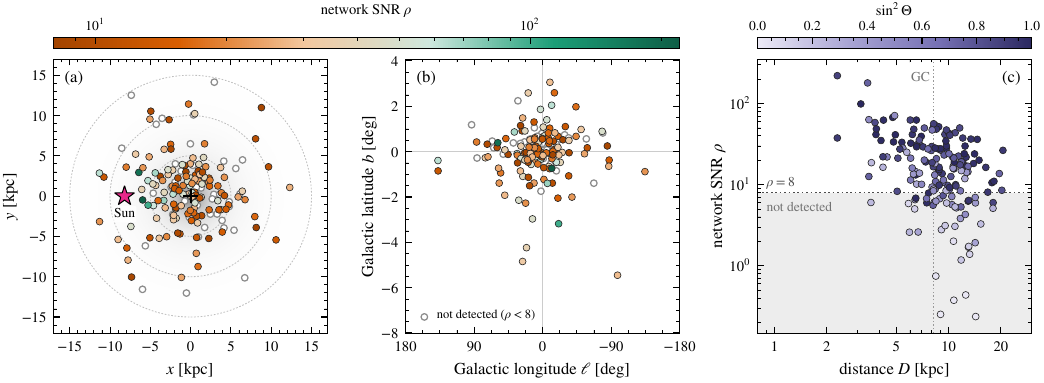}
    \caption{
    Simulated Galactic CCSN population. (a) Face-on view of the Galactic plane, with the Sun marked by the star and the Galactic center by the cross. (b) Sky positions in Galactic longitude $\ell$ and latitude $b$. In panels (a) and (b), the color indicates the network SNR $\rho$, and open circles mark sources below the detection threshold ($\rho<8$). (c) Network SNR as a function of source distance $D$, with the color indicating $\sin^2\Theta$. The horizontal dotted line marks the detection threshold $\rho=8$, and the vertical dotted line marks the distance to the Galactic center.
    }
    \label{fig:population}
\end{figure*}

Figure~\ref{fig:population} shows the spatial and sky distributions of the simulated sources. The sources trace the Galactic disk, with the highest density toward the Galactic center, and are concentrated at low Galactic latitudes. The network SNR spans approximately three orders of magnitude across the population and depends on both the source distance and the inclination. At a given distance, sources with $\sin^2\Theta$ close to unity have the largest SNRs, as expected from the $h_+\propto\sin^2\Theta$ dependence of the bounce signal.

\begin{figure*}[t!]
    \centering
    \includegraphics[width=\textwidth]{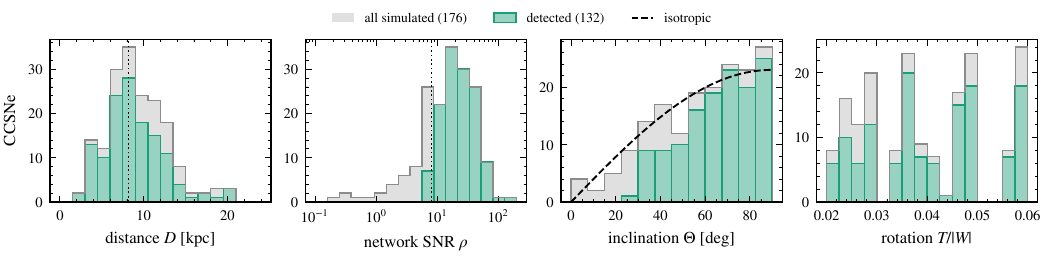}
    \caption{
    Distributions of source properties for the full simulated population (176 CCSNe, gray) and the detected sources (132 CCSNe, green). From left to right, the panels show the source distance $D$, network SNR $\rho$, inclination $\Theta$, and rotation parameter $T/|W|$. The vertical dotted lines in the first two panels mark the distance to the Galactic center and the detection threshold $\rho=8$, respectively. The dashed curve in the third panel shows the isotropic distribution.
    }
    \label{fig:population_hist}
\end{figure*}

Figure~\ref{fig:population_hist} compares the properties of the full and detected populations. The distance distribution peaks near the distance to the Galactic center, and the sources below threshold lie preferentially at larger distances. The inclination distribution of the full population follows the isotropic expectation, whereas the detected sources are shifted toward larger inclinations, for which the bounce signal is stronger. The detected fraction is lower for $T/|W|\lesssim0.03$, for which the bounce signal is weaker, than for more rapidly rotating models~\citep{Abdikamalov14}.

\subsection{Bayesian parameter estimation}
\label{sec:bayesian}

We employ Bayesian inference to estimate the nuclear matter parameters from simulated GW observations. Given detector data $d$ and a set of model parameters $\bm{\theta}$, Bayes' theorem gives the posterior probability distribution
\begin{equation}
    p(\bm{\theta}|d)=
    \frac{p(d|\bm{\theta})p(\bm{\theta})}{p(d)},
    \label{eq:bayes}
\end{equation}
where $p(d|\bm{\theta})$ is the likelihood, $p(\bm{\theta})$ is the prior distribution, and $p(d)\equiv\mathcal{Z}$ is the Bayesian evidence.

We model the signal using the waveform surrogate described above. The plus polarization is
\begin{equation}
    h_+(t)=
    \frac{\sin^2\Theta}{D}\,
    \widetilde{(Dh_+)}\left(t-t_{\rm b};\bm{\lambda},T/|W|,A\right),
    \label{eq:signal_model}
\end{equation}
where $\widetilde{(Dh_+)}$ is the surrogate output, $\bm{\lambda}$ denotes the eight EOS parameters, $t_{\rm b}$ is the bounce time, and $h_\times=0$. The 8 ms surrogate waveform is placed in a 1-s segment, with a 0.5 ms Hann taper applied at each end. The signal is projected onto each detector using Eq.~\eqref{eq:response}, with the antenna patterns and time delays determined by the right ascension, declination, polarization angle $\psi$, and bounce time. The injected signals are the original numerical waveforms of the held-out EOSs rather than surrogate outputs, so the analysis includes the effect of surrogate errors.

Assuming stationary Gaussian detector noise, the log-likelihood is
\begin{equation}
    \ln\mathcal{L}(\bm{\theta})=
    -\frac{1}{2}
    \sum_{k=1}^{N_{\rm det}}
    \left(d_k-h_k(\bm{\theta})|
    d_k-h_k(\bm{\theta})\right)+C,
    \label{eq:likelihood}
\end{equation}
where $d_k$ and $h_k(\bm{\theta})$ are the measured strain and model waveform in detector $k$, respectively, and $C$ is a normalization constant. We use the standard Gaussian-noise transient likelihood implemented in \texttt{Bilby}~\citep{Ashton2019}. The inner product, defined in Eq.~\eqref{eq:inner}, is evaluated over 20--2048 Hz using the power spectral density measured for each event and detector. We do not apply analytic marginalization over any parameter and do not include calibration uncertainties.

The full parameter vector contains 16 parameters, with the priors summarized in Table~\ref{tab:priors}. For the EOS parameters, we adopt Gaussian priors centered on the reference values of Table~\ref{tab:eos_parameters} and truncated at $\pm2\sigma_\theta$, matching the extent of the EOS catalog. The rotational parameters $T/|W|$ and $\log_{10}A$ have uniform priors over the ranges covered by the simulations.

\begin{table}[t]
    \centering
    \caption{
    Prior distributions of the 16 sampled parameters. $\mathcal{N}_{\rm T}$ denotes a Gaussian distribution truncated to the indicated range, $\mathcal{U}$ a uniform distribution, and $\mathcal{N}$ a Gaussian distribution. $\hat{D}$ and $(\hat{\alpha},\hat{\delta})$ are the externally measured distance and sky position, and $\hat{t}_{\rm b}$ is the center of the bounce-time window.
    }
    \label{tab:priors}
    \begin{tabular}{ll}
    \toprule
    Parameter & Prior \\
    \midrule
    EOS parameters $\lambda_i$ & $\mathcal{N}_{\rm T}(\theta_0,\sigma_\theta)$ on $[\theta_0-2\sigma_\theta,\,\theta_0+2\sigma_\theta]$ \\
    $T/|W|$ & $\mathcal{U}[0.02,\,0.06]$ \\
    $\log_{10}(A/{\rm km})$ & $\mathcal{U}[\log_{10}300,\,\log_{10}10000]$ \\
    Inclination $\Theta$ & $p(\Theta)\propto\sin\Theta$ on $[0,\,\pi/2]$ \\
    Polarization angle $\psi$ & $\mathcal{U}[0,\,\pi]$, periodic \\
    Distance $D$ & $\mathcal{N}_{\rm T}(\hat{D},\,0.15\hat{D})$ on $[0.2\hat{D},\,2.5\hat{D}]$ \\
    Right ascension, declination & $\mathcal{N}(\hat{\alpha},3^\circ)$, $\mathcal{N}(\hat{\delta},3^\circ)$ \\
    Bounce time $t_{\rm b}$ & $\mathcal{U}[\hat{t}_{\rm b}-5\,{\rm ms},\,\hat{t}_{\rm b}+5\,{\rm ms}]$ \\
    \bottomrule
    \end{tabular}
\end{table}

For a Galactic CCSN, the distance, sky position, and bounce time will be informed by neutrino and electromagnetic observations~\citep{adams13observing,SNEWS21}. The direction can be reconstructed from neutrino-electron scattering in water Cherenkov detectors with neutron tagging~\citep{Beacom99,Tomas03}. For the gadolinium-loaded Super-Kamiokande detector, the expected accuracy is 3--7$^\circ$ for a CCSN at 10 kpc, depending on the supernova model, and approximately $3^\circ$ for closer events~\citep{Kashiwagi24}. The bounce time can be determined from the onset of the neutrino signal to within a few milliseconds~\citep{Pagliaroli09,Halzen09}, and the distance can be estimated from the neutronization burst with a precision of approximately 5\%~\citep{Kachelriess05, Segerlund21}. An electromagnetic counterpart would localize the source far more precisely, although many Galactic CCSNe may be strongly obscured in the optical band~\citep{adams13observing}. For nearby events, the distance could also be determined from the parallax of the progenitor if it was observed before the explosion, for example by \textit{Gaia}~\citep{GaiaDR3, BailerJones21}. We adopt only the neutrino-based information, which we model as noisy external measurements. For each event, we draw an observed distance $\hat{D}=D\,[1+0.15\,\mathcal{N}(0,1)]$, an observed sky position offset from the true one by a two-dimensional Gaussian with a standard deviation of $3^\circ$ per axis, and a 10-ms bounce-time window whose center lies within $\pm5$ ms of the true bounce time. The corresponding priors are listed in Table~\ref{tab:priors}. Since electromagnetic observations would only tighten these priors, our constraints are conservative in this respect.

We sample the posterior distribution using the nested sampling algorithm~\citep{Skilling06} implemented in \texttt{dynesty}~\citep{Speagle20}, accessed through \texttt{Bilby}. Nested sampling evolves a set of live points toward regions of high likelihood and terminates once the remaining contribution to the evidence becomes negligible. We use 1000 live points and stop the sampling when the estimated remaining contribution to $\ln\mathcal{Z}$ falls below 0.1. To ensure that the results are converged, we compared repeated runs with different sampler settings and adopted the least expensive configuration whose posteriors agree with those of more expensive runs to within the run-to-run scatter. The resulting posteriors contain approximately 5300 samples per event.

We analyze every event with a network SNR of $\rho_{\rm net}\geq8$, which gives 132 events. Each event has its own noise realization and random seed. The inference focuses on the five nuclear matter parameters $m^\star$, $\varepsilon_{\rm sym}$, $L_{\rm sym}$, $K_{\rm sat}$, and $K_{\rm sym}$. Their posterior distributions are marginalized over the remaining 11 parameters, including $\Delta m^\star$, $P_{\rm SNM}$, and $P_{\rm PNM}$. For each event and parameter, we then evaluate the width ratio $r$ defined in Eq.~\eqref{eq:r}, using the 90\% credible interval of the truncated Gaussian prior as the reference width. The representative event shown in Fig.~\ref{fig:corner} is one of these 132 events.

Over all 132 events, the empirical 90\% coverage defined above is 0.97, indicating that the posteriors are mildly conservative rather than over-confident.

\end{document}